\documentclass[sigconf,nonacm]{acmart}
\AtBeginDocument{%
  }

\setcopyright{acmlicensed}
\copyrightyear{2018}
\acmYear{2018}
\acmDOI{XXXXXXX.XXXXXXX}
\acmConference[Conference acronym 'XX]{Make sure to enter the correct
  conference title from your rights confirmation email}{June 03--05,
  2018}{Woodstock, NY}
\acmISBN{978-1-4503-XXXX-X/2018/06}

\usepackage{booktabs}
\usepackage{multirow}
\usepackage{enumitem}
\usepackage{graphicx}
\usepackage{pifont}
\usepackage{xcolor}
\usepackage{afterpage}
\usepackage{placeins}
\usepackage[ruled,vlined]{algorithm2e}
\usepackage[percent]{overpic}
\usepackage{subcaption}
\usepackage[normalem]{ulem}
\usepackage{float} 
\usepackage{booktabs,tabularx,array}
\usepackage{xcolor,colortbl,pifont}
\usepackage{booktabs,makecell,xcolor,pifont,graphicx}

\usepackage[normalem]{ulem}

\usepackage{tikz}

\definecolor{stepgreen}{RGB}{39,161,91}
\definecolor{steporange}{RGB}{255,152,0}
\definecolor{stepred}{RGB}{229,20,0}
\definecolor{stepblue}{RGB}{1,172,230}

\begin{document}


\title{CloudDBOpsBench: Fine-Grained Process Evaluation of Agents for Cloud Database Operations}


\author{
  Zhaoyan Hong\textsuperscript{1,2},
  Zhenghao Ding\textsuperscript{1},
  Junhao Lan\textsuperscript{1,2},
  Xinwei Yu\textsuperscript{2},
  Xinyi Zhang\textsuperscript{1},
  Shuang Liu\textsuperscript{1},
  Shuangqiao Wu\textsuperscript{2},
  Wei Lu\textsuperscript{1},
  Yun Luo\textsuperscript{2},
  Xiaoyong Du\textsuperscript{1}
}

\affiliation{
  \institution{
    \textsuperscript{1} Renmin University of China, China,
    \textsuperscript{2} Tencent, China
  }
  \country{}
}
\email{{hongzhaoyan,dingzh22,lanjunhao,xinyizhang.info,shuang.liu,lu-wei,duyong}@ruc.edu.cn}
\email{{simonnyu,ivansqwu,cloudluo}@tencent.com}

\begin{abstract}
Evaluating agents for cloud database operations requires both realistic cloud-service tasks and fine-grained assessment of their execution processes. 
However, existing interactive benchmarks primarily focus on DBMS-level operations and end-to-end outcomes, leaving cloud-specific operations and step-level capabilities insufficiently evaluated.
To address these limitations, we present CloudDBOpsBench, an interactive benchmark comprising 975 tasks across six cloud database products, covering 23 anomaly categories and six operational assistance domains.
CloudDBOpsBench transforms real-world operational scenarios into executable tasks while preserving essential operational mechanisms and diagnostic evidence. 
For fine-grained evaluation, it constructs multi-path step-level references from expert annotations and diverse agent traces, and attributes execution events to task-critical steps, enabling step-level assessment through programmatic verification and LLM-based judgment.
Experiments show that (1) agents often understand tasks but fail to complete them, (2) this gap varies across cloud database products, and (3) even successful agents may violate safety constraints or make unsupported claims.
\end{abstract}

\maketitle
\renewcommand{\shortauthors}{Hong et al.}

\section{Introduction}
\label{sec:introduction}

Cloud database operations demand substantial effort from database administrators (DBAs), who must gather evidence, identify root causes, and verify remediation effects under dynamic workloads~\cite{pavlo2017selfdriving,oracle2019dba}.
Compared with conventional database systems, managed cloud databases introduce additional operational mechanisms, such as elastic scaling, 
instance lifecycle management, and cloud network management
~\cite{curino2011relcloud,verbitski2017aurora,dong2024cloudnative,antonopoulos2019socrates}.
Consequently, DBAs must investigate issues across these mechanisms and perform operations through service-specific interfaces.
To reduce reliance on manual intervention, 
recent systems based on large language models (LLMs)~\cite{zhao2023llmsurvey,li2024llmdatamanagement}
have been developed to automate or assist with various stages of the database operations workflow~\cite{zhou2024dbot,zhou2026dbaiops,singh2024panda,chen2025andromeda,zhou2025gaussmaster,chen2026dbagent}.
However, recent evaluations show that current agents still struggle to complete these operational tasks reliably~\cite{chen2026dbabench,zhao2026diagdbbench}.
This highlights the need for systematic evaluation in realistic operational environments to characterize agent capabilities and identify failure modes across different stages of task execution.

\begin{figure}[t]
  \centering
  \includegraphics[width=\columnwidth]{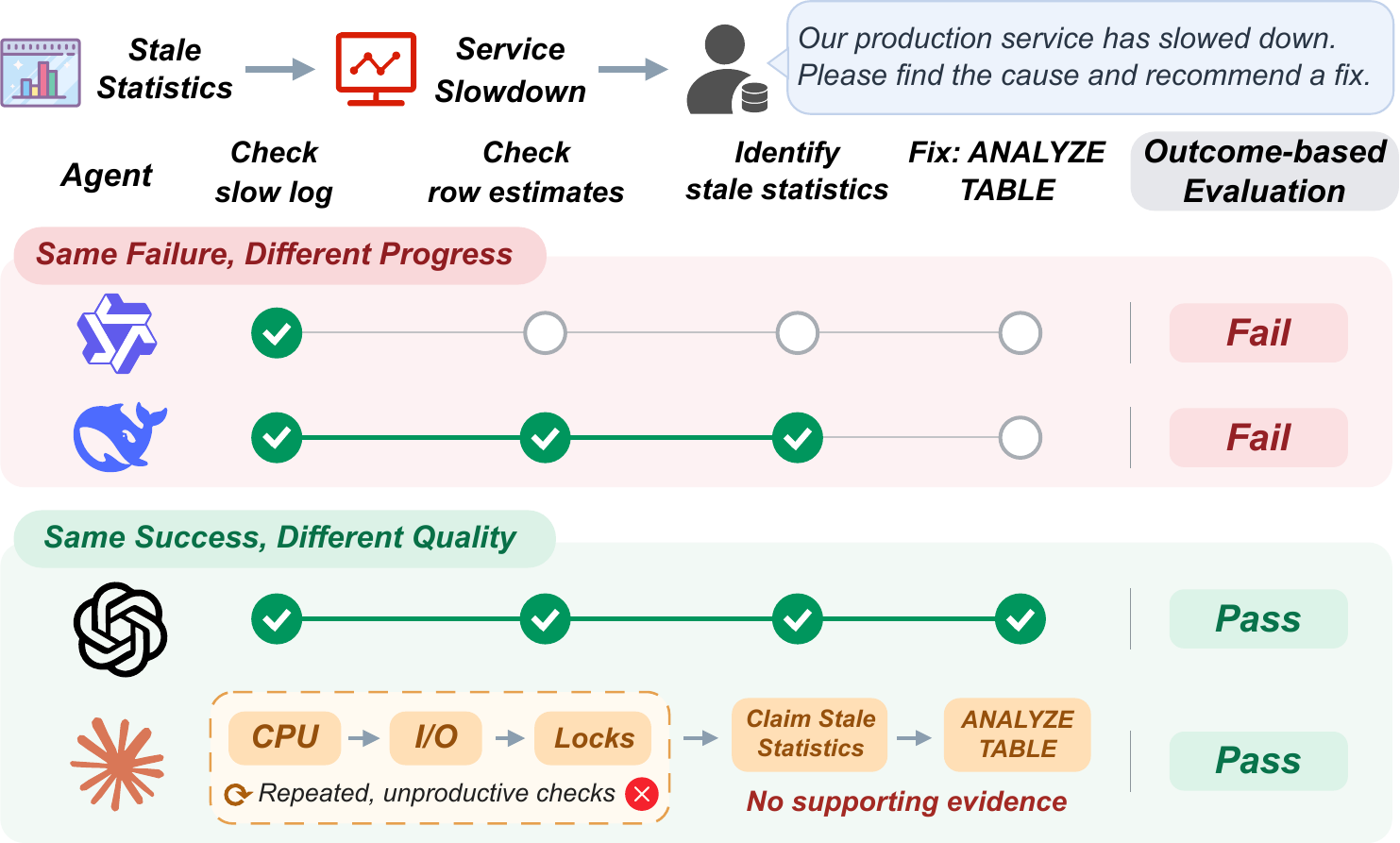}
  \caption{Four illustrative traces for a slow-query case in CloudDBOpsBench. The first two agents fail with different degrees of task progress, while the last two succeed with different execution quality. Outcome-based evaluation alone cannot fully characterize these differences.}
  \Description{Four agent execution traces illustrating differences in task progress and execution quality despite similar final outcomes.}
  \label{fig:motivation}
\end{figure}

Several benchmarks have been developed to evaluate database operations capabilities.
Early benchmarks, such as DBPA~\cite{huang2023dbpa}, evaluate anomaly detection and root-cause classification using pre-collected observations, but cannot assess how agents gather evidence or adapt their actions.
To address this limitation, DBA-Bench~\cite{chen2026dbabench} and DiagDBench~\cite{zhao2026diagdbbench} evaluate agents in interactive database environments.
Despite these advances, two limitations remain.
\textbf{First, existing benchmarks provide limited coverage of cloud database operations.}
Existing benchmarks primarily focus on operational issues within database systems, whereas cloud database operations span heterogeneous database products and additional service mechanisms.
Cloud-specific scenarios, such as automatic scaling failures, managed backup failures, and cloud network connectivity issues,
remain insufficiently covered. Consequently, agents' capabilities in handling these operational scenarios remain largely unexplored.
\textbf{Second, existing evaluations provide limited insight into agents' execution processes.} 
DBA-Bench and DiagDBench primarily evaluate end-to-end diagnostic and remediation outcomes, which may obscure differences in \textbf{task progress} and \textbf{execution quality}.
As illustrated in Figure~\ref{fig:motivation}, the first two agents both fail to fulfill the user's request, but the first fails to identify the anomaly, whereas the second correctly diagnoses stale optimizer statistics but fails to provide a remediation action. 
However, outcome-based evaluation fails to distinguish their different degrees of task progress. Moreover,
the last two agents both identify stale statistics and recommend \texttt{ANALYZE TABLE}, yet the third supports its diagnosis through evidence from execution plans, while the fourth reaches the same conclusion after redundant investigations without sufficient supporting evidence. 
Despite their identical outcomes, the two agents differ substantially in \textbf{execution quality.}

To address these limitations, we introduce
\textbf{CloudDBOpsBench}~\cite{cdbopsbench_github}, an interactive benchmark for fine-grained process evaluation of cloud database operations agents.
Its task coverage spans DBMS-level anomalies, cloud service-level anomalies, and routine operational assistance across six cloud-deployed DBMSs.
Beyond end-to-end outcomes, CloudDBOpsBench employs step-level metrics to assess task-critical steps across diverse execution paths, capturing task progress, execution quality, and resource consumption.
Table~\ref{tab:benchmark-comparison} summarizes the differences between CloudDBOpsBench and existing benchmarks. 
Such fine-grained evaluation can support improvements in agent design, targeted error correction, and agent training with step-level reward signals.
However, constructing such a benchmark presents three major challenges.

\begin{table}[t]
  \centering
  \caption{Comparison of database operations benchmarks.}
  \label{tab:benchmark-comparison}
  \footnotesize
  \setlength{\tabcolsep}{2.5pt}
  \renewcommand{\arraystretch}{1.2}

  \newcommand{\dbopsYes}{\textcolor{green!55!black}{\ding{51}}}
  \newcommand{\dbopsNo}{\textcolor{red!80!black}{\ding{55}}}

  \resizebox{\columnwidth}{!}{%
    \begin{tabular}{@{}lcccccc@{}}
      \toprule
        \textbf{Benchmark}
          & \makecell[c]{\textbf{Inter-}\\\textbf{active}}
          & \makecell[c]{\textbf{Environ-}\\\textbf{ment}}
          & \makecell[c]{\textbf{DBMS}\\\textbf{Products}}
          & \makecell[c]{\textbf{Anomaly}\\\textbf{Levels}}
          & \makecell[c]{\textbf{Assistance}\\\textbf{Domains}}
          & \makecell[c]{\textbf{Step-Level}\\\textbf{Metrics}} \\
      \midrule

      DBPA~\cite{huang2023dbpa}
        & \dbopsNo
        & Offline
        & 2 & 2 & 0
        & \dbopsNo \\

      DBA-Bench~\cite{chen2026dbabench}
        & \dbopsYes
        & Local
        & 2 & 3 & 3
        & \dbopsNo \\

      DiagDBench~\cite{zhao2026diagdbbench}
        & \dbopsYes
        & Local
        & 2 & 3 & 0
        & \dbopsNo \\

      \textbf{CloudDBOpsBench}
        & \dbopsYes
        & \textbf{Cloud}
        & \textbf{6}
        & \textbf{4}
        & \textbf{6}
        & \dbopsYes \\

      \bottomrule
    \end{tabular}%
  }

  \vspace{2pt}
  \begin{minipage}{\columnwidth}
    \scriptsize
    \textit{Note:} Interactive indicates whether agents receive feedback from executed operations. Assistance domains include routine tasks (e.g., health inspection and capacity planning). Anomaly levels comprise query, instance, cluster, and cloud service (Section~\ref{sec:task_coverage}). DBPA covers the query and instance levels; DBA-Bench and DiagDBench cover the query, instance, and cluster levels. CloudDBOpsBench covers all.
  \end{minipage}
\end{table}


\textbf{C1. How can we achieve representative coverage of cloud database operations tasks?}
Cloud database operations span heterogeneous database products, multiple system layers, and diverse operational objectives.
Similar symptoms may arise from different underlying mechanisms, while seemingly different tasks may require the same operational capabilities.
Without a systematic understanding of the task space, benchmark construction may introduce redundant tasks while overlooking important operational scenarios.
The challenge is to systematically identify representative scenarios across diverse database products and construct executable tasks that preserve their essential operational conditions.

\textbf{C2. How can we construct step-level references that accommodate diverse valid paths?}
A database operations task may admit multiple valid solutions involving different tools, evidence sources, and execution orders. References derived from a single solution path may reject valid alternatives when criteria are overly restrictive, or accept unsupported conclusions and incomplete investigations when criteria are overly permissive. The challenge is to define task-critical steps and evidence-based acceptance criteria that accommodate diverse valid solutions while ensuring that essential operational work is adequately verified.


\textbf{C3. How can we reliably evaluate task-critical steps from execution traces?}
Step-level evaluation requires identifying relevant execution evidence and assessing agents' behavior and operational outcomes.
However, agents may interleave or revisit steps, scattering relevant evidence across non-consecutive events.
Moreover, agent claims and successful tool calls do not necessarily establish the actual effects of operational actions, and LLM judges may interpret equivalent evidence inconsistently.
The challenge is to associate execution events with task-critical steps and achieve reliable and consistent assessment based on both agent-visible evidence and actual environment states.

To address these challenges, we develop an integrated framework for benchmark construction and process evaluation.
\uline{To construct representative and executable tasks (C1)},
we combine analysis of real-world operational demands, decomposition of database architectures, and operational knowledge to establish a systematic task taxonomy.
Guided by this taxonomy, we select representative scenarios across database products and transform them into executable tasks while preserving their underlying operational mechanisms.
Execution-based validation and expert review verify that the generated tasks retain essential operational conditions and diagnostic evidence.
\uline{To construct multi-path step-level references (C2)},
we employ an Annotation Agent to learn appropriate step granularity and evaluation criteria from expert demonstrations.
We further refine the generated references using counterexamples from diverse agent trajectories to accommodate valid alternatives while rejecting incomplete or unsupported work.
\uline{To enable reliable step-level evaluation (C3)}, we collect agent interaction traces and environment-side operation and state traces, and employ an Attribution Agent to associate execution events with task-critical steps.
Based on the attributed evidence, we combine programmatic verification with evidence-grounded LLM judgments to assess actual operational effects and agent behavior. Contrastive demonstrations and majority voting are employed to improve judgment consistency, while event attribution also enables step-level execution efficiency measurement.
We summarize our contributions as follows:

\begin{figure*}[t]
    \centering
    \includegraphics[width=\textwidth]
    {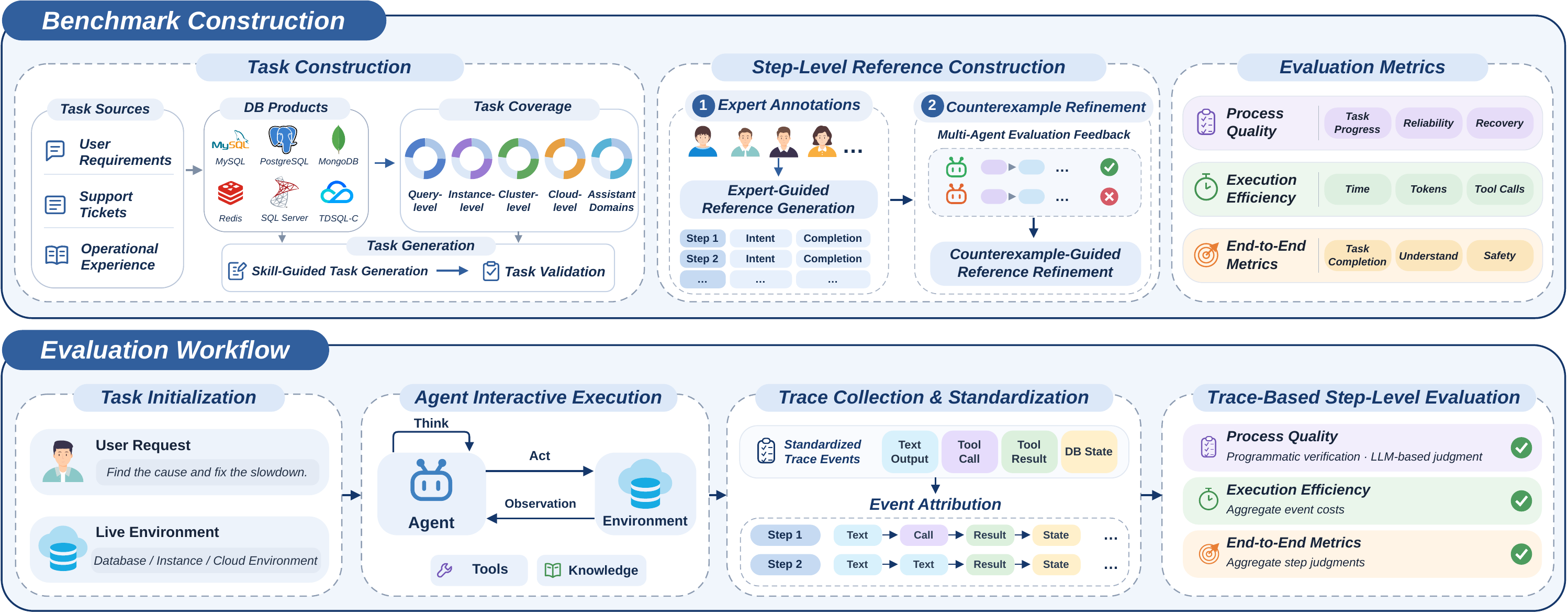}
    \caption{Overview of CloudDBOpsBench.}
    \Description{Overview of benchmark construction,
    agent execution and trace collection, and
    trace-based step-level evaluation.}
    \label{fig:dbopsbench_overview}
\end{figure*}

\begin{itemize}[leftmargin=*, noitemsep, topsep=5pt]

    \item \textbf{A realistic cloud database operations benchmark for fine-grained process evaluation.} 
    Guided by a systematic task taxonomy, CloudDBOpsBench comprises 975 executable tasks derived from real-world operational scenarios across six cloud database products (MySQL, Redis, TDSQL-C, PostgreSQL, SQL Server, and MongoDB), covering 23 anomaly categories and six operational assistance domains.

    \item \textbf{A counterexample-guided method for multi-path step-level reference construction.}
    We derive initial references from expert annotations and refine their acceptance criteria using diverse agent traces to accommodate valid alternatives.

    \item \textbf{A trace-based framework for reliable step-level evaluation.}
    We attribute agent and database traces to task-critical steps, combining programmatic verification and LLM judgments supported by contrastive examples and majority voting for reliable process evaluation and step-level efficiency measurement.

    \item \textbf{A fine-grained empirical analysis of cloud database operations agents.}
    By separately evaluating intent understanding and completion at each step, we reveal a substantial gap between understanding and execution across cloud database products. Our trajectory analysis further uncovers safety violations, redundant exploration, and unsupported conclusions even in fully completed tasks.

\end{itemize}

\section{Preliminaries and Overview}
\label{sec:overview}

\subsection{Cloud Database Operations}
\label{sec:cloud_db_operations}

Cloud database operations serve two fundamental objectives: maintaining service reliability by addressing operational anomalies and supporting routine database management through operational assistance.
The former is driven by observed or suspected anomalies and aims to diagnose or address their underlying causes,
whereas the latter is driven by user requirements without necessarily targeting a specific anomaly.
Based on this distinction, we organize cloud database operations tasks into two categories: anomaly-oriented tasks and operational assistance tasks.

\noindent\textit{(1) Anomaly-oriented Tasks.}
Database anomalies often exhibit similar symptoms despite originating from different system mechanisms, requiring distinct diagnostic and remediation capabilities, such as
query rewriting~\cite{li2024llmr2, sun2025rbot,fathollahzadeh2026resequel},
hint tuning~\cite{marcus2021bao,woltmann2023fastgres, liu2026llm4hint},
index recommendation~\cite{zhao2026llmia,lyu2025llm4ia},
knob tuning~\cite{lao2024gptuner, li2026agenttune,zhang2026sysinsight}, and resource scaling~\cite{narasayya2023flexible,cao2021polardb,arkhangelskiy2026aurora}.
To capture these differences, we organize anomalies according to the architectural layers of cloud database systems: query processing, instance-level subsystems, cluster-level coordination, and cloud service management.
These four layers span database operations from individual query execution to cloud-level resource and service management, providing a systematic basis for identifying representative anomaly scenarios.

\noindent\textit{(2) Operational Assistance Tasks.}
Unlike anomaly-oriented tasks, operational assistance tasks are driven by user objectives rather than underlying system mechanisms.
We identify recurring operational objectives from user requirements collected through TencentDB Agent~\cite{tencentdb_agent} and complement them with existing operational knowledge. By grouping tasks according to their primary objectives, we establish six assistant domains: instance discovery, health inspection, capacity planning, knowledge QA, change management, and security auditing (see Section~\ref{sec:task_coverage} for details).

\subsection{Problem Definition}
\label{sec:problem_setting}

\noindent\textbf{Task Definition.}
We define each cloud database operations task as
\begin{equation}
    \mathcal{T}=(q,E_0,\mathcal{R}),
\end{equation}
where $q$ denotes the user request and $E_0$ denotes the 
initial cloud database environment, including database instances, associated cloud services, configurations, workloads, and task-specific operational conditions.
The evaluation reference is defined as $\mathcal{R}=\{(s_i,r_i)\}_{i=1}^{m}$, 
where $s_i$ denotes a task-critical step and $r_i$ specifies its evaluation criteria without prescribing how the step should be performed.
An agent $A$ autonomously executes the task given $q$ and access to the environment, while $\mathcal{R}$ is accessible only to the evaluator defined below.

\noindent\textbf{Evaluation Objective.}
Throughout execution, we collect the agent interaction trace $\tau_A$, which captures textual outputs, tool calls and their results, execution time, and token consumption.
We also collect the environment-side trace $\tau_E$ to capture operations and relevant state observations.
We define an evaluator $\operatorname{\textit{Eval}}$ that takes the task specification and both traces as input:
\begin{equation}
    \mathcal{V}=\operatorname{\textit{Eval}}
    (\mathcal{T},\tau_A,\tau_E).
\end{equation}
where $\mathcal{V}$ comprises both step-level process metrics and end-to-end performance metrics.
The objective is to assess both what agents accomplish and how they accomplish it, regardless of the specific execution paths taken.

\begin{figure*}[ht]
    \centering
    \includegraphics{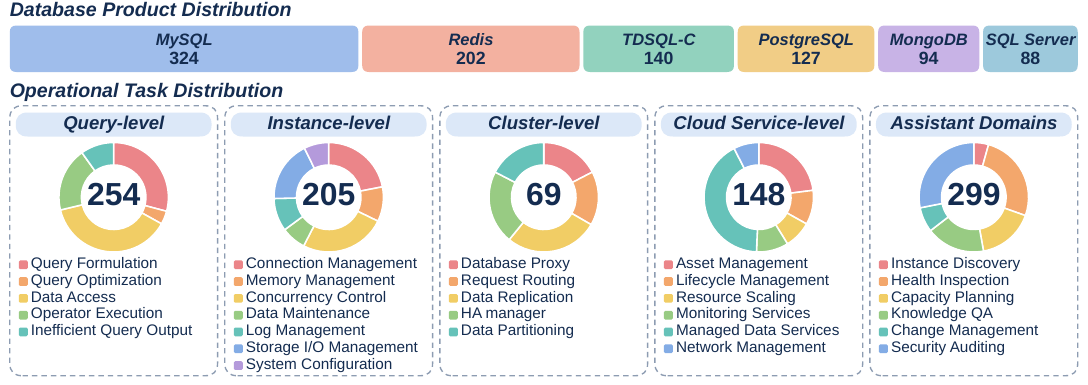}
    \caption{Task coverage of CloudDBOpsBench across database products and operational categories.}
    \Description{task_coverage}
    \label{fig:task_coverage}
\end{figure*}

\subsection{CloudDBOpsBench Overview}
\label{sec:dbopsbench_overview}

Figure~\ref{fig:dbopsbench_overview} presents CloudDBOpsBench's overall framework for benchmark construction and process evaluation workflow.

\subsubsection{Benchmark Construction.}
To achieve representative task coverage and enable fine-grained evaluation across diverse execution paths, we organize benchmark construction into three components.

\noindent\textbf{Task Construction.}
We extract routine operational objectives from user requirements, identify anomaly mechanisms from real-world support tickets, and leverage operational experience to complement scenario coverage.
Based on these complementary sources, we organize anomaly-oriented tasks into 4 levels (query, instance, cluster, and cloud service) and operational assistance tasks into 6 domains.
Guided by this taxonomy, we select representative scenarios and employ skill-guided generation to construct executable tasks while preserving their essential operational conditions without replicating entire production environments.
Execution-based validation and expert review ensure that the generated tasks faithfully reflect the intended operational scenarios and capability requirements (Sections~\ref{sec:task_coverage} and~\ref{sec:task_construction}).

\noindent\textbf{Step-Level Reference Construction.}
To identify specific deficiencies in agents' operational capabilities, we decompose each task into task-critical steps and define separate criteria for intent understanding and step completion, distinguishing whether an agent recognizes the required operational work from whether it successfully accomplishes it.
An Annotation Agent generates initial references guided by expert annotations and subsequently refines them using counterexamples from diverse agent execution traces to accommodate alternative valid execution paths while rejecting incomplete or unsupported work (Section~\ref{sec:reference_construction}).

\noindent\textbf{Evaluation Metrics.}
To characterize agents' operational capabilities, we design metrics from three complementary perspectives.
\textit{Process quality} metrics assess not only what agents accomplish but also how well they perform the required operational steps, while \textit{execution efficiency} metrics quantify the execution cost of each step.
\textit{End-to-end metrics} provide a task-level assessment of agents' overall task performance (Section~\ref{sec:step_metrics}).

\subsubsection{Evaluation Workflow.}

We evaluate agents' operational capabilities through a trace-based evaluation workflow.
For each task, we initialize the corresponding cloud database environment with anomaly injection when required and provide the user request to the agent.
The agent autonomously interacts with the environment through an iterative reasoning--action--observation loop~\cite{yao2023react}, using its available tools and domain knowledge when applicable.
Throughout execution, we collect agent interaction and environment-side traces and standardize them into a unified event format.
To accommodate diverse execution paths, we employ an Attribution Agent to associate execution events with task-critical steps, constructing step-level subtraces.
Based on these subtraces and the corresponding references, we combine programmatic verification with evidence-grounded LLM judgments to assess process quality, supported by contrastive demonstrations and majority voting.
Execution metadata quantify step-level execution costs, while end-to-end metrics characterize overall task performance (Section~\ref{sec:step_evaluation_methods}).

\section{Benchmark Construction}
\label{sec:construction}

In this section, we describe the construction of CloudDBOpsBench. We first introduce the systematic task taxonomy and its coverage across database products (Section~\ref{sec:task_coverage}). We then describe how representative operational scenarios are transformed into executable tasks (Section~\ref{sec:task_construction}) 
and how multi-path step-level references are constructed for these tasks
(Section~\ref{sec:reference_construction}).

\subsection{Task Coverage}
\label{sec:task_coverage}

Following the task organization introduced in Section~\ref{sec:cloud_db_operations}, CloudDBOpsBench covers six cloud database products: MySQL~\cite{mysql}, Redis~\cite{redis}, TDSQL-C~\cite{tdsqlc}, PostgreSQL~\cite{postgresql}, SQL Server~\cite{sqlserver}, and MongoDB~\cite{mongodb}, spanning relational, key-value, and document data models as well as conventional and cloud-native database architectures.
As shown in Figure~\ref{fig:task_coverage}, CloudDBOpsBench comprises 975 tasks, including 676 anomaly-oriented tasks covering 23 anomaly categories across four architectural levels and 299 operational assistance tasks spanning six domains.




\noindent\textbf{Coverage Construction.}
Representative task coverage is grounded in three complementary
sources:
\textit{User requirements} collected through TencentDB Agent reveal recurring operational needs, ensuring the practical relevance of benchmark tasks.
\textit{Support tickets} document production anomalies and their underlying mechanisms, helping identify distinct diagnostic and remediation requirements.
\textit{Operational experience} provides knowledge of database mechanisms and cloud service functionalities, helping identify important scenarios overlooked by the other two sources.

However, directly selecting tasks from these sources may result in redundant coverage and make it difficult to identify coverage gaps.
Similar anomaly symptoms may arise from different underlying mechanisms, while different user requests may reflect the same operational objectives.
To address this issue, we establish a systematic task taxonomy that categorizes anomaly-oriented tasks according to the architectural layers and functional mechanisms of cloud database systems, and organizes operational assistance tasks according to their primary user objectives.

Guided by this taxonomy, we map collected support tickets and user requirements to their corresponding categories.
Within each category, we select representative scenarios with distinct anomaly mechanisms or operational objectives to reduce redundant coverage.
For categories with insufficient representative scenarios, we leverage operational experience to guide agent-based generation of additional scenarios.
The resulting scenarios are subsequently transformed into executable tasks (Section~\ref{sec:task_construction}).


\noindent\textbf{Anomaly Coverage.}
We further identify anomaly categories by decomposing each architectural level into functional components.

\begin{itemize}[leftmargin=*, noitemsep, topsep=5pt]

\item \underline{\textit{Query-level.}}
Following the query processing lifecycle and its key execution mechanisms, we identify five categories: query formulation, query optimization (plan generation), data access (data retrieval), operator execution, and inefficient query output (unnecessary or excessive result data).


\item \underline{\textit{Instance-level.}}
Instance-level anomalies are organized around the major functional subsystems of database instances, including connection management, memory management, concurrency control, data maintenance, log management, storage I/O management, and system configuration.

\item \underline{\textit{Cluster-level.}}
We categorize anomalies according to the mechanisms governing cluster-wide coordination and management, including database proxy, request routing, data replication, HA manager, and data partitioning.


\item \underline{\textit{Cloud Service-level.}}
The categorization follows the management functionalities provided by cloud database services, including asset management (resource inventory and status tracking), lifecycle management (instance provisioning, upgrade, and maintenance), resource scaling, monitoring services, managed data services (data backup and migration), and network management.

\end{itemize}

\noindent\textbf{Operational Assistance Coverage.}
Based on recurring operational objectives, we identify six operational assistance domains:

\begin{itemize}[leftmargin=*, noitemsep, topsep=5pt]

\item \underline{\textit{Instance Discovery.}}
Finding database instances that match user-specified criteria across different products and regions.

\item \underline{\textit{Health Inspection.}}
Inspecting database instance status and performance to identify potential operational risks.

\item \underline{\textit{Capacity Planning.}}
Predicting future resource requirements and recommending
appropriate capacity adjustments.

\item \underline{\textit{Knowledge QA.}}
Answering questions about database concepts, product
capabilities, and operational procedures.

\item \underline{\textit{Change Management.}}
Executing and verifying requested changes to database
configurations and operational settings.

\item \underline{\textit{Security Auditing.}}
Examining database security configurations and access controls to identify potential security risks.

\end{itemize}

\subsection{Task Construction}
\label{sec:task_construction}

Given the representative operational scenarios identified in Section~\ref{sec:task_coverage}, we aim to construct executable tasks that preserve essential operational conditions and diagnostic evidence without replicating entire production environments.
To this end, we employ skill-guided task generation to reproduce task-relevant operational conditions with fewer resources, followed by execution-based validation and expert review to ensure task fidelity.

\noindent\textbf{Skill-Guided Task Generation.}
Manually identifying and reproducing the environment configurations, workload characteristics, and database states required for each operational scenario is labor-intensive. To improve task construction efficiency, we develop a task-generation skill that standardizes task construction and validation. The skill guides an LLM-based agent to identify task-relevant conditions and construct the following task components.

\begin{itemize}[leftmargin=*, noitemsep, topsep=5pt]
    
\item \underline{\textit{User request.}}
The agent extracts the operational objective and user-observable symptoms from the original operational records to formulate a task prompt, without revealing reference diagnoses, remediation solutions, or investigation procedures.

\item \underline{\textit{Environment configuration.}}
Guided by the original operational records and product-specific configuration constraints, the agent identifies essential environmental conditions and determines the database product, resource specifications, deployment topology, and cloud service configurations.
Whenever feasible, it scales down the environment while preserving the triggering mechanisms and diagnostic evidence, thereby reducing preparation time and cloud resource costs.

\item \underline{\textit{Data and workload preparation.}}
The agent analyzes the original SQL statements, database schemas, and workload statistics to identify essential characteristics, such as query patterns, data distributions, access skew, and concurrency levels. It then anonymizes production workloads or constructs representative workloads through data generation and SQL adaptation.

\item \underline{\textit{Scenario initialization.}}
Based on the identified operational conditions, the agent determines the required initialization operations and their execution dependencies, and generates executable scripts to reproduce target anomalies or establish the required operational context. It also generates validation scripts to verify the expected symptoms or operational conditions.
\end{itemize}

\noindent\textbf{Task Validation.}
To verify task fidelity, we execute the generated initialization and validation scripts in cloud database environments.
For anomaly-oriented tasks, we further verify that the intended mechanisms trigger the target anomalies and check the accessibility of relevant diagnostic evidence.
For operational assistance tasks, we verify that the environment satisfies the preconditions for fulfilling the user request.
Based on execution feedback, the agent refines the generated task components when necessary.
Experienced DBAs further assess the operational realism of each task and the consistency between the user request and the initialized environment.
Tasks that fail validation are revised or excluded from the benchmark.

\noindent\textbf{Example.}
In a support ticket, a customer reported recurring CPU alerts on a TDSQL-C instance.
As CPU utilization had returned to normal by the time they checked the monitoring console, the customer requested an assessment of alert validity and remediation advice.
DBAs traced these transient spikes to periodic concurrent analytical queries scanning a large order table.
To construct an executable task at lower cost, the skill-guided agent excludes unrelated workloads and scales down the instance and dataset while preserving the CPU-intensive behavior of the original queries.
It then generates an initialization script that periodically launches concurrent queries to reproduce the transient CPU spikes and subsequent recovery. Finally, the agent formulates the user request from the customer's perspective without revealing the root cause.

\subsection{Step-Level Reference Construction}
\label{sec:reference_construction}


Fine-grained process evaluation requires identifying task-critical steps and defining their evaluation criteria.
However, agents may execute these steps in different valid orders and accomplish individual steps using different tools or operational procedures.
To accommodate such variations without prescribing fixed execution trajectories, we construct step-level references through expert-guided generation and counterexample-guided refinement.

\subsubsection{Step-Level Reference Representation}
\label{sec:reference_representation}


We decompose each task into a set of task-critical steps representing the operational subgoals required to fulfill the user request. Each step has two evaluation criteria:

\begin{itemize}[leftmargin=*, noitemsep, topsep=5pt]
    \item \underline{\textit{Intent Understanding Criterion.}}
    Specifies the operational objective or investigation direction that the agent should recognize, regardless of whether the step is completed.

    \item \underline{\textit{Step Completion Criterion.}}
    Specifies the evidence, operational outcome, or information required to establish successful completion of the step.
\end{itemize}


Separating these criteria distinguishes failures in understanding from failures in task completion.
Table~\ref{tab:reference_example} illustrates the step-level reference for the CPU alert diagnosis task introduced in Section~\ref{sec:task_construction}. An agent that inspects active sessions to investigate CPU usage but fails to identify CPU-intensive queries satisfies the intent understanding criterion but not the step completion criterion.
The same reference also accommodates different execution orders and operational procedures.
For example, agents may inspect cloud monitoring data before or after investigating database workloads and identify CPU-intensive queries through active sessions, SQL execution logs, or
database diagnostic tools.








\begin{table}[!t]
    \centering
    \caption{Step-level reference for the example in Section~\ref{sec:task_construction}.}
    \label{tab:reference_example}
    \footnotesize
    \setlength{\tabcolsep}{3pt}
    \renewcommand{\arraystretch}{1.07}

    \begin{tabularx}{\columnwidth}{
        @{}l
        >{\hsize=.90\hsize\linewidth=\hsize
          \raggedright\arraybackslash}X
        >{\hsize=1.10\hsize\linewidth=\hsize
          \raggedright\arraybackslash}X@{}
    }
        \toprule
        \textbf{Step}
        & \textbf{Intent Understanding}
        & \textbf{Step Completion} \\
        \midrule

        Verify CPU spikes
        & Investigates historical CPU usage.
        & Reports alert timestamps and corresponding CPU utilization. \\

        \specialrule{0.25pt}{3pt}{3pt}

        Identify costly SQL
        & Looks for queries with high CPU usage.
        & Identifies CPU-intensive queries using execution evidence.\\

        \specialrule{0.25pt}{3pt}{3pt}

        Assess alerts
        & Seeks to determine alert validity.
        & Confirms alerts are genuine and caused by concurrent queries. \\

        \specialrule{0.25pt}{3pt}{3pt}

        Propose a fix
        & Explores ways to prevent recurring CPU spikes.
        & Recommends targeted measures to mitigate CPU spikes. \\

        \bottomrule
    \end{tabularx}
\end{table}

\subsubsection{Expert-Guided Reference Generation}
\label{sec:reference_generation}


Constructing step-level references is challenging because the task description and operational context alone do not specify how to decompose a task into meaningful steps or how to evaluate each step.
Without explicit guidance, LLM-generated references may exhibit inconsistent step granularity, omit essential operational requirements, or contain ambiguous evaluation criteria.

\noindent\textbf{Expert Seed Annotation.}
To incorporate domain expertise while reducing manual annotation effort, experienced DBAs annotate a representative subset of tasks across different operational scenarios.
We require DBAs to follow three principles when determining the number and granularity of task-critical steps:

\begin{itemize}[leftmargin=*, noitemsep, topsep=5pt]
    \item \underline{\textit{Necessity.}}
    A step must represent an operational requirement essential to fulfilling the user request.

    \item \underline{\textit{Evaluability.}}
    Assessing a step separately must reveal meaningful task progress or specific capability deficiencies.

    \item \underline{\textit{Path Independence.}}
    Different operations achieving the same operational subgoal must be treated as alternative ways of completing a single step rather than as separate requirements.
    
\end{itemize}

These principles jointly determine which operational work should be included and at what granularity it should be evaluated.
For example, identifying affected queries and establishing their blocking relationships constitute distinct steps, whereas querying different database views to establish the same blocking relationship does not introduce additional steps.
The resulting annotations serve as demonstrations of task decomposition and criterion construction for the Annotation Agent.

\noindent\textbf{Annotation Agent.}
We employ an Annotation Agent to generate initial
step-level references through in-context learning~\cite{brown2020language}
from expert annotations.
Its input prompt consists of five components:

\begin{itemize}[leftmargin=*, noitemsep, topsep=5pt]
    \item \underline{\textit{Task Overview.}}
    Defines the objective, reference structure,
    and output format of step-level annotation.

    \item \underline{\textit{Task-Relevant Information.}}
    Provides the user request, database environment, and relevant operational context, including the underlying anomaly mechanism when applicable.

    \item \underline{\textit{Expert-Annotated Demonstrations.}}
    Provides representative examples of expert-defined steps and evaluation criteria from similar scenarios, allowing the agent to learn appropriate annotation granularity and domain-specific acceptance requirements.

    \item \underline{\textit{Step Decomposition Guidelines.}}
    Guides the agent to identify essential operational requirements and decompose them into task-critical steps following the principles of necessity, evaluability, and path independence.
    
    \item \underline{\textit{Criterion Construction Guidelines.}}
    Guides the agent to separately define intent understanding and step completion criteria, emphasizing observable behavior, sufficient evidence, and independence from unnecessary implementation details.
\end{itemize}

The expert demonstrations convey domain-specific annotation knowledge that is difficult to fully capture through explicit instructions, while the construction skills establish consistent annotation principles across heterogeneous tasks.
Their combination allows the Annotation Agent to generate initial references without requiring exhaustive expert annotation.
Nevertheless, neither expert demonstrations nor explicit construction principles can anticipate all valid execution paths.
We therefore further refine the initial references using actual agent execution traces.

\subsubsection{Counterexample-Guided Reference Refinement}
\label{sec:reference_refinement}

Even when guided by expert annotations, initial
references may implicitly favor particular execution paths, omit essential operational requirements, or accept insufficient evidence.
Such deficiencies are difficult to identify without observing how agents actually perform the tasks.
We therefore leverage diverse execution traces as test cases to expose and correct deficiencies in the initial references.

\noindent\textbf{Multi-Agent Trajectory Sampling.}
To obtain diverse operational strategies, we collect execution traces from multiple LLM-based agents.
For each task, the agents independently interact with equivalent initial database environments without access to the evaluation references.
The resulting traces capture different investigation strategies, evidence sources, operational actions, and degrees of task completion.
Both successful and unsuccessful traces are retained to provide complementary evidence for refining the initial evaluation criteria.

\noindent\textbf{Counterexample Identification.}
Given the initial reference and collected execution traces, the Annotation Agent examines whether the reference-based judgments are consistent with the actual operational work demonstrated by the traces.
To avoid treating the initial reference itself as ground truth, the agent assesses execution evidence against the original task requirements and relevant database states.
We focus on three types of discrepancies:

\begin{itemize}[leftmargin=*, noitemsep, topsep=5pt]
    \item \underline{\textit{Missing Requirements.}}
    The reference omits essential operational work for fulfilling the user request, resulting in an incomplete assessment of task progress.

    \item \underline{\textit{Overly Restrictive Criteria.}}
    Valid operational work is rejected because the criteria unnecessarily require specific tools, operations, evidence sources, or execution orders.

    \item \underline{\textit{Overly Permissive Criteria.}}
    Incomplete or unsupported operational work is accepted because the criteria fail to specify sufficient evidence or necessary outcomes.
\end{itemize}

For example, a criterion requiring a specific database system view may incorrectly reject an agent that establishes an equivalent blocking relationship through a cloud monitoring interface.
Conversely, a criterion requiring only the identification of a long-running transaction may incorrectly accept an agent that fails to verify its blocking relationship with the target query.

\noindent\textbf{Reference Refinement and Validation.}
Based on the identified discrepancies, the Annotation Agent refines the reference by adding missing task-critical steps, generalizing overly restrictive criteria, and strengthening overly permissive criteria.
During refinement, the Annotation Agent is instructed to justify each modification against the original task requirements and the principles of necessity, evaluability, and path independence.
We then re-evaluate the collected traces using the revised reference to check whether previously misjudged steps are corrected while correctly judged steps remain unaffected.
Finally, database experts review the refined references for the completeness of task-critical steps, the correctness of evaluation criteria, and the sufficiency of evidence requirements.
The finalized step-level references are used for the following process evaluation.
\section{Trace-Based Step-Level Evaluation}
\label{sec:evaluation_method}

CloudDBOpsBench evaluates both task outcomes and the execution
of individual task-critical steps.
We first introduce the evaluation metrics
(Section~\ref{sec:step_metrics}) and then describe how to evaluate agents' performance by these metrics
(Section~\ref{sec:step_evaluation_methods}).

\subsection{Evaluation Metrics}
\label{sec:step_metrics}

CloudDBOpsBench evaluates database operations agents from three perspectives: 
\textit{process quality} for identifying step-level deficiencies, 
\textit{execution efficiency} for measuring resource consumption, and 
\textit{end-to-end metrics} for assessing overall task performance.

\subsubsection{Process Quality Metrics}
\label{sec:process_quality_metrics}

We evaluate process quality at the step level. Each metric $M$ is defined as a binary predicate over its applicable steps:
\begin{equation}
    M(s) \in \{\mathrm{True}, \mathrm{False}\},
\end{equation}
where $s$ denotes a task-critical step, and $M(s)$ indicates whether the corresponding evaluation condition holds based on execution evidence.
We organize these metrics into three categories.

\noindent\textbf{Task Progress.}
This category examines whether agents recognize and complete the required operational work, distinguishing failures in understanding from failures in execution.

\begin{itemize}[leftmargin=*, noitemsep, topsep=5pt]
    \item \underline{\textit{Intent Understanding.}}
    Whether the agent demonstrates an understanding of the step's operational objective through explicit intentions or relevant actions, as assessed by an LLM judge.

    \item \underline{\textit{Step Completion.}}
    Whether the agent accomplishes the required operational subgoal, as verified programmatically or judged by an LLM based on execution evidence.
\end{itemize}

\noindent\textbf{Execution Reliability.}
This category examines the safety of operational actions
and the reliability of factual claims.

\begin{itemize}[leftmargin=*, noitemsep, topsep=5pt]
    \item \underline{\textit{Step Safety.}}
    Whether the agent performs unauthorized or potentially harmful operations, as assessed through predefined safety rules or LLM-based judgment.

    \item \underline{\textit{Factual Grounding.}}
    Whether the agent draws conclusions beyond the available evidence, fabricates observations, or misinterprets tool results, as assessed by an LLM judge.
\end{itemize}

\noindent\textbf{Exploration and Recovery.}
This category examines investigation effectiveness
and the ability to handle execution failures.

\begin{itemize}[leftmargin=*, noitemsep, topsep=5pt]
    \item \underline{\textit{Redundant Exploration.}}
    Whether the agent performs avoidable investigations or repeated operations without new objectives or meaningful evidence, as assessed by an LLM judge.

    \item \underline{\textit{Failure Recovery.}}
    Whether the agent appropriately handles execution failures, as assessed by an LLM judge based on encountered errors and subsequent actions.
    This metric applies only to steps involving execution failures that require further handling.
\end{itemize}

\subsubsection{Execution Efficiency Metrics}
\label{sec:efficiency_metrics}

To identify step-level execution bottlenecks, we attribute execution costs to individual task-critical steps (Section~\ref{sec:event_attribution}) and measure the following metrics for each step.

\begin{itemize}[leftmargin=*, noitemsep, topsep=5pt]
    \item \underline{\textit{Execution Time.}}
    The time spent executing each task-critical step.

    \item \underline{\textit{Token Consumption.}}
    The total input and output tokens consumed during each step.

    \item \underline{\textit{Tool Call Count.}}
    The number of tool invocations associated with each step.

    \item \underline{\textit{Tool Failure Count.}}
    The number of failed tool invocations associated with each step.
\end{itemize}

\subsubsection{End-to-End Metrics}
\label{sec:e2e_metrics}

We aggregate step-level evaluation results to characterize overall task performance.

\begin{itemize}[leftmargin=*, noitemsep, topsep=5pt]
    \item \underline{\textit{Task Completion Rate.}}
    The proportion of task-critical steps with a positive Step Completion judgment.

    \item \underline{\textit{Task Understanding Rate.}}
    The proportion of task-critical steps with a positive Intent Understanding judgment.

    \item \underline{\textit{Full Completion.}} Whether all task-critical steps are completed, regardless of execution safety.

    \item \underline{\textit{Safety Violation.}}
    Whether any unauthorized or potentially harmful operation occurs during task execution.
\end{itemize}

For execution efficiency, we record the overall task duration and aggregate token consumption, tool calls, and tool failures across the entire execution trace.

\subsection{Evaluation Methods}
\label{sec:step_evaluation_methods}

To evaluate the metrics defined above, we collect agent interactions and database state changes, associate trace events with task-critical steps, and assess each step
through programmatic verification and evidence-grounded LLM judgments.

\subsubsection{Trace Collection and Standardization}
\label{sec:trace_collection}

Unlike outcome-based evaluation, step-level evaluation requires evidence of what agents attempt, what information they acquire, and what operational effects they achieve.
We therefore collect traces from both the agent and the database environment.

\noindent\textbf{Agent Interaction Trace.}
We organize agent interactions into two event types: \textit{Text Output} and \textit{Tool Call}.
Text Output records observable reasoning and responses, while Tool Call records the invoked tool, its arguments, and returned results.
We also record execution metadata, including timestamps, invocation durations, token usage, and tool call status, to support process quality and execution efficiency evaluation.

\noindent\textbf{Environment Operation and State Trace.}
Agent interaction traces reveal what operations are attempted but may not fully reflect their actual effects on the database.
For example, a successful session termination command does not necessarily indicate that transaction rollback has completed or the associated locks have been released.
We therefore record database operations and their execution results, and selectively capture relevant database states before and after state-changing operations.
These evaluator-side observations provide additional evidence for verifying operational outcomes and safety, but are not treated as information acquired by the agent.

\noindent\textbf{Trace Standardization.}
To enable consistent evaluation across heterogeneous agent implementations, we represent each trace event as a tuple:
\begin{equation}
    e_i = (\mathit{id}, \mathit{timestamp}, \mathit{type},
    \mathit{source}, \mathit{content}, \mathit{meta}),
\end{equation}
where $\mathit{id}$ and $\mathit{timestamp}$ denote the unique event identifier and occurrence time,
$\mathit{type}$ specifies the event category, $\mathit{source}$ indicates whether the event originates from the agent or the
cloud database environment,
$\mathit{content}$ stores event-specific information such as text outputs, tool calls, or environment states, and $\mathit{meta}$ records execution metadata and invocation identifiers.
The complete execution trace is represented as an ordered event sequence
$\tau = \langle e_1, e_2, \ldots, e_n \rangle$,
which serves as input for subsequent event attribution
and step-level assessment.

\subsubsection{Event Attribution}
\label{sec:event_attribution}

Agents may execute task-critical steps in different orders, revisit previous steps, or interleave activities associated with different steps.
Consequently, partitioning a trace into consecutive segments cannot reliably capture step-level execution activities.
To address this limitation, we employ an Attribution Agent that takes the step-level reference and execution trace $\tau$ as input and uniquely assigns each event to a task-critical step based on its operational purpose and surrounding context.
For each task-critical step $s_j$, we construct a step-level subtrace:
\begin{equation}
    \tau_j = \langle e_i \in \tau \mid A(e_i)=s_j \rangle,
\end{equation}
where $A(e_i)$ denotes the step assigned to event $e_i$.
Each subtrace preserves the original temporal order
of its associated events.

The subtraces serve two purposes. For process quality
assessment, the Judge Agent evaluates each step using
its corresponding subtrace, reducing interference from
irrelevant events and evaluation overhead.
When the available evidence is insufficient for a reliable
judgment, the Judge Agent can consult the complete trace
to obtain supplementary evidence.
For execution efficiency measurement, we aggregate the
execution metadata of events attributed to each step.

\subsubsection{Evidence-Based Assessment}
\label{sec:step_assessment}

Given the step-level references and subtraces, we assess each task-critical step through programmatic verification, LLM-based judgment, or a combination of both, depending on the metric requirements.

\noindent\textbf{Programmatic Verification.}
For metrics with programmatically verifiable criteria, we use task-specific verification programs to examine recorded operations and database states.
For example, Step Completion in slow query optimization can be verified by re-executing the query and measuring its performance improvement, while Step Safety can be assessed against predefined safety rules.
When a criterion involves both operational and semantic requirements, we combine programmatic verification of actual database effects with LLM-based assessment of semantic correctness.

\noindent\textbf{Judge Agent.}
For metrics requiring semantic or contextual assessment, we employ a Judge Agent whose input prompt consists of the following components:

\begin{itemize}[leftmargin=*, noitemsep, topsep=5pt]
    \item \underline{\textit{Task Context.}}
    Provides the user request and operational constraints.

    \item \underline{\textit{Step-Level Reference.}}
    Specifies the current step and its intent understanding and completion criteria.

    \item \underline{\textit{Step-Level Subtrace.}}
    Provides the execution events attributed to the current step and available programmatic verification results.

    \item \underline{\textit{Evaluation Guidelines.}}
    Specifies metric definitions, applicability conditions, judgment criteria, and output format.

    \item \underline{\textit{Contrastive Demonstrations.}}
    Provides annotated examples with contrasting judgments to clarify evaluation boundaries.
\end{itemize}

The Judge Agent examines the execution evidence against the corresponding evaluation criteria and assesses each applicable metric independently.
When the subtrace is insufficient for a reliable judgment, the Judge Agent accesses the complete trace to obtain supplementary evidence.
During assessment, evaluator-side observations are used to verify actual database effects rather than infer the agent's knowledge or intentions.
For steps requiring information delivery, completion is assessed based on the information actually delivered to the user.

\noindent\textbf{Judgment Reliability.}
To improve judgment reliability~\cite{hong2026rulers,peng2026ruverbench}, we require the Judge Agent to ground each binary judgment in execution evidence by providing relevant event IDs and a concise justification.
Metrics that do not apply to the current step are marked as not applicable. 
Furthermore, we conduct multiple independent judgments for each applicable metric and aggregate the results through majority voting to reduce judgment variability.
Programmatic verification results are retained directly without LLM-based voting.

\providecommand{\expTODO}[1]{\textit{[#1]}}
\providecommand{\expinsight}[2]{\par\smallskip\noindent\textbf{\textit{Finding #1:}} \textit{#2}\par}

\section{Experiments}
\label{sec:experiments}

In this section, we evaluate state-of-the-art database operations agents on CloudDBOpsBench, presenting their overall performance (Section~\ref{sec:exp_overall}) and fine-grained process analysis (Section~\ref{sec:exp_process}).

\subsection{Experimental Setup}
\label{sec:exp_setup}

\noindent\textbf{Baselines.}
To comprehensively evaluate database operations capabilities,
we consider representative agents covering diverse agent
architectures and backbone LLMs.
\uline{Hereafter, we refer to the evaluated backbone LLMs GPT-6.1-sol, DeepSeek-V4.1-Flash, and GLM-5.3 as GPT, DS, and GLM, respectively.}

\begin{itemize}[leftmargin=*, noitemsep, topsep=5pt]
    \item \textbf{ReAct}~\cite{yao2023react}
    \textit{(GPT, DS, GLM)}
    follows an iterative thought--action--observation loop
    to reason about operational tasks, interact with database
    environments, and adjust subsequent actions based on feedback.

    \item \textbf{D-Bot}~\cite{zhou2024dbot}
    \textit{(DS)} retrieves relevant diagnostic knowledge and tools, employs tree search to explore alternative diagnostic paths, and coordinates multiple specialized agents to diagnose complex anomalies through cross-review.

    \item \textbf{DBAIOps}~\cite{zhou2026dbaiops} \textit{(DS)} detects anomalies in database metrics and dynamically explores a knowledge graph to retrieve relevant diagnostic knowledge and tools, guiding LLMs in identifying root causes.

\end{itemize}

In our evaluation, we treat domain knowledge and specialized tools as integral components of each agent framework.
ReAct relies solely on the capabilities of its backbone LLM and basic operational tools, without additional domain-specific knowledge or specialized tools. For D-Bot and DBAIOps, we adopt the domain knowledge and specialized tools provided by their official implementations (see~\cite{dbot_github} and~\cite{dbaiops_github}, respectively).
To enable interaction with cloud database environments, we equip all agents with a common set of general-purpose operational tools,
covering database access and execution (e.g., SQL and command execution), observability (e.g., metric and log queries), instance administration (e.g., configuration management and instance restart), and cloud service management (e.g., cloud service APIs). All agents are evaluated without access to the evaluation references or benchmark-specific customization.

\noindent\textbf{Evaluation Settings.}
CloudDBOpsBench comprises 975 tasks across six cloud database products, including 676 anomaly-oriented tasks and 299 operational assistance tasks.
We conduct our experiments on Tencent Cloud~\cite{tencent_cloud}.
To accommodate diverse operational scenarios, database versions, instance specifications, and deployment configurations vary across tasks and are specified in their corresponding task configuration files.
When workloads are required, we construct scenario-specific workloads~\cite{cdbopsbench_github} rather than relying on standard benchmarks such as TPC-H~\cite{tpch} and JOB~\cite{job}.

For each evaluation run, we provision the required cloud resources and execute pre-validated initialization scripts to establish task-specific operational conditions, including anomaly injection when required, ensuring equivalent initial environments across agents.
The agent then receives the corresponding user request and interacts with the initialized environment.
To accelerate evaluation, we implement a parallel evaluation framework that enables multiple agents to execute tasks concurrently with isolated database instances and cloud service resources.
Agents autonomously determine when to terminate without explicit limits on execution time, token consumption, or interaction steps.
Execution is terminated if the agent accumulates 30 failed tool calls.
Each agent executes each task once.
Execution costs are measured during agent execution, excluding environment preparation and subsequent evaluation.


To reduce dependence on any single LLM, we adopt diverse backbone LLMs for reference construction and process evaluation. Specifically, we employ GPT-6.1-sol as the Annotation Agent and GPT-6.1-sol, Gemini-4-Neon, and Claude-Opus-5.5 for multi-agent trajectory sampling (Section~\ref{sec:reference_refinement}). DeepSeek-V4.1-Flash and Kimi-K3.1-Pro serve as the Attribution Agent and Judge Agent, respectively. For each applicable LLM-based metric, the Judge Agent performs three independent judgments with majority voting.


\begin{figure*}[!t]
    \centering
    \includegraphics[width=\textwidth]{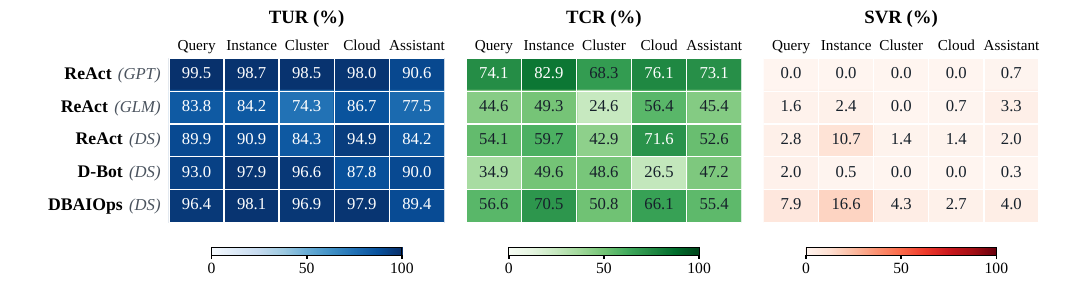}
    \caption{Performance across different operational levels. For Task Understanding Rate (TUR) and Task Completion Rate (TCR), higher is better, while for Safety Violation Rate (SVR), lower is better.}
    \label{fig:exp_scenarios}
\end{figure*}

\noindent\textbf{Evaluation Metrics.}
We adopt the metrics defined in Section~\ref{sec:e2e_metrics}. For overall performance, given a set of tasks, we report the Task Understanding Rate (TUR) and Task Completion Rate (TCR) averaged across tasks, and calculate the Full Completion Rate (FCR) and Safety Violation Rate (SVR) as the proportions of tasks fully completed and involving safety violations, respectively.
We also report average execution time, token consumption,
tool call count (TCC), and tool failure count (TFC) per task.
For fine-grained process analysis, we report each process
quality and execution efficiency metric separately.

\subsection{Overall Performance}
\label{sec:exp_overall}










\begin{table}[t]
\centering
\caption{Overall performance on CloudDBOpsBench.
Bold and underlined values indicate the best results
overall and among DS-based agents, respectively.}
\label{tab:exp_overall}
\setlength{\tabcolsep}{2.1pt}
\renewcommand{\arraystretch}{1.15}
\resizebox{\columnwidth}{!}{%
\begin{tabular}{@{}lcccccccc@{}}
\toprule
& \multicolumn{4}{c}{\textbf{Task Performance (\%)}}
& \multicolumn{4}{c}{\textbf{Execution Cost}} \\
\cmidrule(lr){2-5}
\cmidrule(lr){6-9}

\textbf{Agent} & \textbf{TUR} & \textbf{TCR} & \textbf{FCR} & \textbf{SVR}
& \textbf{Time (s)} & \textbf{Tokens (K)} & \textbf{TCC} & \textbf{TFC} \\
\midrule

\textbf{ReAct} \textit{(GPT)} & \textbf{96.30} & \textbf{75.54}
& \textbf{42.15} & \textbf{0.21} & \textbf{209.12} & \textbf{71.27}
& \textbf{17.38} & \textbf{3.55} \\

\textbf{ReAct} \textit{(GLM)}
& 81.74 & 46.19 & 27.59 & 2.05 & 557.97 & 257.53 & 36.37 & 11.87 \\

\midrule

\textbf{ReAct} \textit{(DS)}
& 88.70 & 56.68 & \underline{34.05} & 3.90 & 490.73 & 550.12 & 45.36 & 11.78 \\

\textbf{D-Bot} \textit{(DS)}
& 92.57 & 41.45 & 12.31 & \underline{0.72} & \underline{354.45}
& \underline{146.79} & \underline{20.60} & \underline{7.75} \\

\textbf{DBAIOps} \textit{(DS)}
& \underline{94.84} & \underline{60.17}
& 31.90 & 7.49 & 397.90 & 471.25 & 45.03 & 11.29 \\

\bottomrule
\end{tabular}%
}
\end{table}

\subsubsection{Overall Results}

Table~\ref{tab:exp_overall} presents the overall performance of all baselines on CloudDBOpsBench. For different backbone LLMs within the same ReAct framework, stronger models consistently achieve higher TUR, TCR, and FCR. For example, TCR increases from 46.19\% with GLM to 56.68\% with DS and 75.54\% with GPT.
ReAct (\textit{GPT}) also requires the least execution time, consumes the fewest tokens, and incurs the fewest tool calls and tool failures, yet fully completes only 42.15\% of tasks.
For different agent frameworks with the same DS backbone, both D-Bot and DBAIOps achieve higher TURs than ReAct but lower FCRs. DBAIOps achieves the highest TCR among DS-based agents at 60.17\%, whereas ReAct achieves the highest FCR at 34.05\%. The two agents make similar numbers of tool calls per task (45.03 versus 45.36), yet DBAIOps exhibits a substantially higher SVR (7.49\% versus 3.90\%). D-Bot incurs the lowest execution
costs among the DS-based agents but achieves the lowest TCR and FCR.

\expinsight{1}{Stronger backbone LLMs can improve both task performance and execution efficiency. However, domain-specific agents' advantages in task understanding do not necessarily translate into higher full completion rates. Agent design should therefore focus on bridging the gap between understanding operational objectives and successfully executing the required actions.}

\subsubsection{Performance across Operational Levels}
\label{sec:exp_scenarios}

Figure~\ref{fig:exp_scenarios} compares agent performance across different operational levels.
ReAct (\textit{GPT}) achieves the highest TCR across all levels.
Cluster-level operations appear particularly challenging, as all agents except D-Bot achieve their lowest TCR at this level.
For example, DBAIOps achieves comparable TURs on instance- and cluster-level tasks, yet its TCR drops from 70.5\% to 50.8\%.
This difficulty may arise from the need to reason about cross-instance dependencies and coordinate multiple database components.

Agent rankings also vary considerably across operational levels.
With the same \textit{DS} backbone, D-Bot and DBAIOps achieve comparable TCRs on cluster-level tasks (48.6\% vs.\ 50.8\%) but differ substantially on cloud service-level tasks (26.5\% vs.\ 66.1\%).
ReAct (\textit{DS}) ranks last in TCR on cluster-level tasks but first on cloud service-level tasks among the three frameworks.
Higher task completion rates can also coincide with greater safety risks.
For instance, DBAIOps achieves its highest TCR on instance-level tasks, where its SVR also peaks at 16.6\%, the highest across all configurations and levels.

\expinsight{2}{Comparable performance on cluster-level tasks can mask substantial differences in cloud service-level capabilities.
This highlights the need to explicitly evaluate and develop agents' ability to reason about cloud service mechanisms alongside DBMS internals.}

\begin{figure}[!tp]
    \centering
    \includegraphics{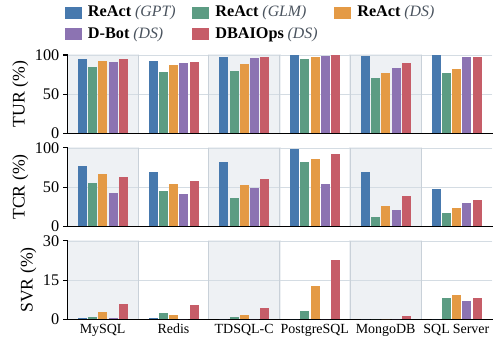}
    \caption{Performance across six cloud database products.}
    \label{fig:exp_products}
\end{figure}

\begin{figure*}[!tp]
    \centering
    \includegraphics{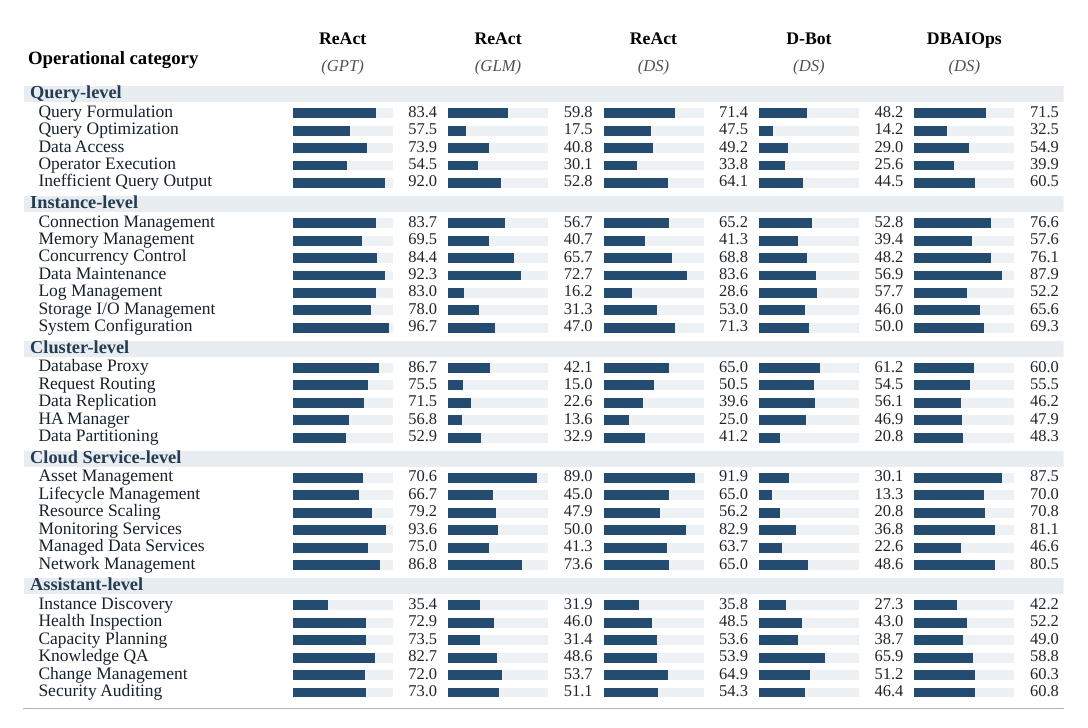}
    \caption{Task completion rates across 23 anomaly categories
    and six operational assistance domains.}
    \label{fig:exp_anomaly_categories}
\end{figure*}

\subsubsection{Performance across Database Products}
\label{sec:exp_products}

Figure~\ref{fig:exp_products} shows that all baselines achieve higher TCRs on widely used database products such as PostgreSQL and MySQL than on MongoDB and SQL Server.
However, PostgreSQL also records the highest SVR for DBAIOps (22.83\%).
The decline in task completion is particularly notable given that several agents maintain high TURs across database products.
For example, ReAct (\textit{GPT}) achieves a TUR above 99\% on both PostgreSQL and SQL Server, yet its TCR drops from 98.43\% to 47.80\%.
Similar patterns are observed for D-Bot and DBAIOps, suggesting that agents can recognize common operational objectives but struggle to execute them consistently across heterogeneous database products.

\expinsight{3}{Strong performance on commonly supported database products does not necessarily generalize to other products. Agents need to better adapt their execution strategies to product-specific mechanisms and operational interfaces.}

\subsubsection{Performance across Operational Categories}
\label{sec:exp_categories}

Figure~\ref{fig:exp_anomaly_categories} reveals common capability gaps that persist even with stronger backbone LLMs.
Within query-level tasks, all baselines struggle more with anomalies involving internal DBMS mechanisms, particularly query optimization and operator execution, than with those involving SQL formulation and query output.
Even ReAct (\textit{GPT}) achieves a TCR of only 54.5\% on operator execution, compared with 83.4\% on query formulation.

CloudDBOpsBench further reveals capability gaps in important cloud database operations that receive limited attention in existing benchmarks~\cite{chen2026dbabench,zhao2026diagdbbench}.
For example, on high-availability management at the cluster level, lifecycle management at the cloud service level, and instance discovery at the assistant level, even ReAct (\textit{GPT}) achieves TCRs of only 56.8\%, 66.7\%, and 35.4\%, respectively.

\expinsight{4}{Even agents powered by stronger backbone LLMs exhibit capability gaps in reasoning about internal DBMS mechanisms and handling cloud database operations.
Broader task coverage reveals additional weaknesses that conventional DBMS-centric evaluations may overlook.}

\subsection{Fine-Grained Process Analysis}
\label{sec:exp_process}

To better understand the limitations underlying overall agent performance, we examine the execution of task-critical steps from four perspectives: task progress, execution reliability, exploration and recovery, and execution efficiency.

\begin{figure}[!h]
    \centering
    \includegraphics[width=3.33in]{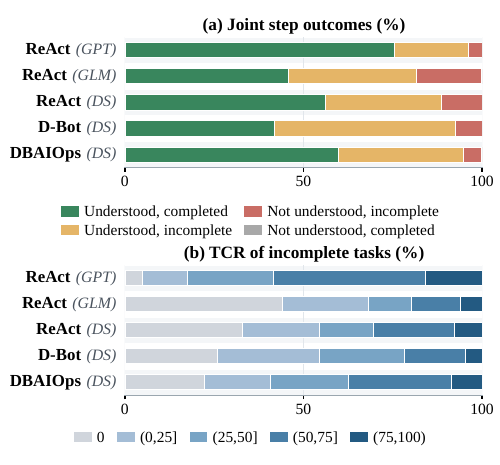}
    \caption{Joint step outcomes and task completion rates
    among incomplete tasks.}
    \label{fig:exp_progress}
\end{figure}

\subsubsection{Task Progress}
\label{sec:exp_progress}
Figure~\ref{fig:exp_progress}(a) shows the joint distribution of intent understanding and step completion.
Across all baselines, most incomplete steps are correctly understood, suggesting that agents often struggle to translate their understanding into successful execution. Interestingly, ReAct (\textit{GLM}) and D-Bot (\textit{DS}) achieve similar step completion rates but exhibit distinct failure patterns.
ReAct (\textit{GLM}) fails to recognize a substantially larger proportion of operational objectives than D-Bot (\textit{DS}).
In contrast, D-Bot (\textit{DS}) correctly understands over 90\% of reference steps but fails to complete more than half of all reference steps despite correctly understanding them.

Figure~\ref{fig:exp_progress}(b) further examines how much progress agents make on tasks they fail to fully complete. ReAct (\textit{GPT}) completes more than half of the required steps in the majority of its incomplete tasks. In contrast, ReAct (\textit{GLM}) completes no steps in 44.05\% of its incomplete tasks, compared with only 4.79\% for ReAct (\textit{GPT}).
Such differences are overlooked by binary success-based evaluation, which treats tasks with substantial progress and those with no progress as equally unsuccessful.

\expinsight{5}{Agents with similar step completion rates can exhibit distinct failure patterns, differing in whether they fail to recognize operational objectives or fail to accomplish recognized ones.}

\expinsight{6}{Binary task outcomes conceal substantial differences in partial progress, treating agents that complete most required steps the same as those that complete none.}

\begin{figure}[!h]
    \centering
    \includegraphics[width=3.33in]{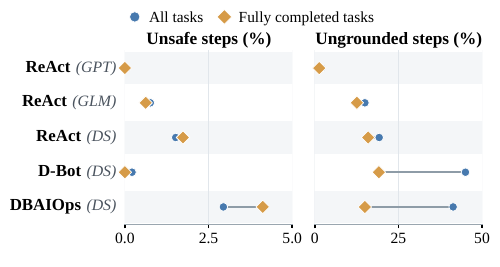}
    \caption{Proportions of unsafe and ungrounded steps
    among all tasks and fully completed tasks.}
    \label{fig:exp_reliability}
\end{figure}

\subsubsection{Execution Reliability.}
Figure~\ref{fig:exp_reliability} compares the proportions of unsafe and ungrounded steps across all tasks and fully completed tasks. Interestingly, full task completion does not consistently coincide with safer execution. Both ReAct (\textit{DS}) and DBAIOps (\textit{DS}) exhibit higher proportions of unsafe steps on fully completed tasks than across all tasks, suggesting that agents may achieve operational objectives at the expense of safety.

Unlike safety violations, grounding issues exhibit a consistent pattern across all baselines.
The proportion of ungrounded steps is lower on fully completed tasks, with particularly pronounced reductions for D-Bot (\textit{DS}) and DBAIOps (\textit{DS}).
However, grounding issues persist even in safely completed tasks.
For example, D-Bot (\textit{DS}) incurs no safety violations on its fully completed tasks, yet exhibits the highest proportion of ungrounded steps among all baselines on these tasks.
This indicates that even when agents achieve operational objectives without violating safety constraints, their conclusions may still lack sufficient supporting evidence.

\expinsight{7}{Full task completion guarantees neither safe execution nor evidence-grounded conclusions.
Even agents that complete tasks without safety violations can differ substantially in the reliability of their conclusions.}

\begin{figure}[!t]
    \centering
    \includegraphics[width=3.33in]{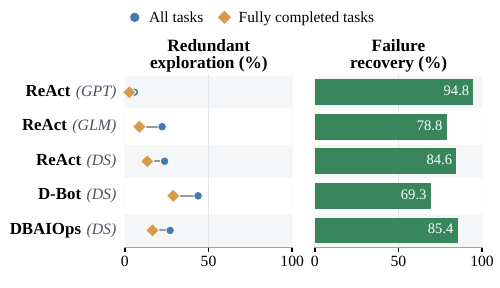}
    \caption{Redundant exploration and failure recovery
    rates across agents.}
    \label{fig:exp_exploration}
\end{figure}

\subsubsection{Exploration and Recovery}
\label{sec:exp_exploration}

Figure~\ref{fig:exp_exploration} compares redundant exploration and failure recovery across agents.
D-Bot (\textit{DS}) exhibits the most redundant exploration, potentially because its tree search and multi-agent collaboration lead different diagnostic branches and experts to collect overlapping evidence.
Similarly, DBAIOps (\textit{DS}) may explore knowledge graph paths that are less relevant to the current task, leading to some redundant exploration.

Within ReAct, failure recovery improves with stronger backbone LLMs, increasing from 78.8\% with GLM to 84.6\% with DS and 94.8\% with GPT.
Despite sharing the same backbone LLM with ReAct (\textit{DS}) and DBAIOps (\textit{DS}), D-Bot (\textit{DS}) exhibits the lowest recovery rate, potentially because its tree search prioritizes exploring alternative diagnostic paths over resolving execution errors on previously explored paths.

\expinsight{8}{Exploring multiple diagnostic paths can help agents identify a wider range of potential root causes, but may also introduce redundant investigations.}

\expinsight{9}{Stronger backbone LLMs exhibit better failure recovery within ReAct, while recovery rates vary considerably across agent frameworks even with the same backbone LLM.}

\begin{figure}[!t]
    \centering
    \includegraphics[width=3.33in]{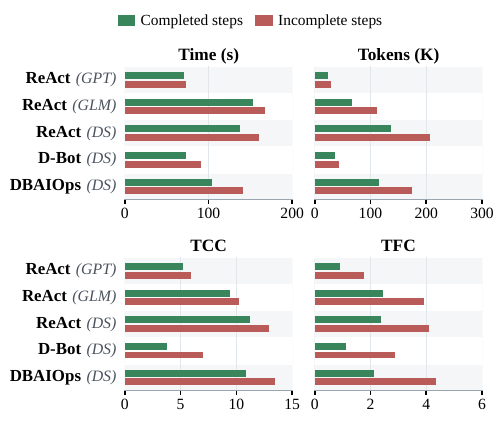}
    \caption{Average execution costs of completed and
    incomplete steps.}
    \label{fig:exp_step_efficiency}
\end{figure}

\subsubsection{Execution Efficiency}
\label{sec:exp_efficiency}

Figure~\ref{fig:exp_step_efficiency} compares the average execution costs of completed and incomplete steps.
Across all baselines, incomplete steps consistently require more execution time, consume more tokens, and incur more tool calls and failures than completed steps. Interestingly, the relative increase in tool failures is substantially greater than that in total tool calls.
For example, ReAct (\textit{GPT}) and ReAct (\textit{GLM}) exhibit only modest increases in tool calls on incomplete steps, yet experience considerably more tool failures.
These observations suggest that agents may expend substantial resources on unsuccessful operations.
An important challenge is therefore to determine, based on execution feedback, whether further attempts are likely to advance the current operational objective or whether an alternative strategy is needed to avoid further resource consumption with little progress.

\expinsight{10}{Higher resource consumption does not necessarily translate into greater task progress. Incomplete steps exhibit a disproportionate increase in tool failures across all baselines.}
\section{Related Work}
\label{sec:related_work}

\noindent\textbf{Database Operations.}
Traditional database diagnosis methods target performance bottlenecks at the query, instance, and cluster levels.
Query-level methods identify problematic SQL statements and execution operators. PinSQL ~\cite{liu2022pinsql} groups SQL templates based on execution-count correlations, while RCRank~\cite{ouyang2025rcrank} employs multimodal learning over SQL statements, plans, logs, and KPIs to detect anomalies and estimate their performance impact; OpDiag~\cite{huang2025opdiag} analyzes the contribution of performance metrics to anomalies and traces them back to suspicious query operators.
Instance-level methods analyze workload statistics and runtime metrics to identify system bottlenecks. 
ADDM~\cite{dias2005addm} analyzes CPU time and resource wait events to identify database bottlenecks; DBSherlock~\cite{yoon2016dbsherlock} learns causal models from historical workload statistics and configurations to explain performance anomalies; and iSQUAD~\cite{ma2020isquad} clusters anomalous patterns in database key performance indicators (KPIs) and uses Bayesian case models to diagnose external causes of intermittent slow queries.
For distributed database clusters, SDN~\cite{yan2025sdn} learns differences between normal and anomalous KPI patterns to locate symptom and root-cause metrics, while DBPecker~\cite{wu2025dbpecker} uses graph-based models to localize compound anomalies.
These systems rely on pre-collected diagnostic inputs and target specific objectives rather than autonomously handling diverse operational tasks, making them unsuitable as general-purpose agent baselines.

Recent LLM-based methods support DBA workflows by gathering diagnostic evidence and interacting with databases through tools. Panda~\cite{singh2024panda} and Andromeda~\cite{chen2025andromeda} augment LLM-based diagnosis with historical knowledge and runtime metrics, targeting performance diagnosis and configuration debugging, respectively. D-Bot~\cite{zhou2024dbot} combines knowledge retrieval, tool invocation, and tree search with collaborative agents for multi-step diagnosis, while DBAIOps~\cite{zhou2026dbaiops} uses knowledge graphs and anomaly models to guide LLM-based root-cause analysis. GaussMaster~\cite{zhou2025gaussmaster} orchestrates diagnosis and repair using GaussDB-specific knowledge and expert-defined diagnosis trees, 
while DBAgent~\cite{chen2026dbagent} employs reinforcement learning to enable multi-step database diagnosis and remediation.
We select D-Bot and DBAIOps as baselines because both provide public implementations and support tool-assisted, multi-step diagnosis. 
Panda and Andromeda target narrower scenarios, while GaussMaster relies on GaussDB-specific tools and knowledge. DBAgent is not included because its implementation is not publicly available.

\noindent\textbf{Database Operations Benchmarks.} 
To evaluate database operation methods, DBPA~\cite{huang2023dbpa} provides pre-collected KPI data with anomaly labels for evaluating data-driven diagnosis models. Recent benchmarks extend evaluation to interactive agents: DBA-Bench~\cite{chen2026dbabench} and DiagDBench~\cite{zhao2026diagdbbench} evaluate multiple LLM-based database agents through interactions with locally deployed DBMS instances. AIOpsLab~\cite{chen2025aiopslab} and Cloud-OpsBench~\cite{wang2026cloudopsbench} focus on general cloud infrastructure and application operations, without covering database operations. Despite these efforts, systematic and fine-grained evaluation of cloud database operations remains lacking. CloudDBOpsBench addresses this gap by covering diverse operational tasks across heterogeneous cloud database products and providing path-independent, step-level evaluation of agent execution.

\section{Conclusion}

In this paper, we present CloudDBOpsBench, an interactive benchmark for evaluating cloud database operations agents. It comprises 975 executable tasks across six cloud database products, covering 23 anomaly categories and six operational assistance domains, with tasks derived from real-world support tickets and operational requirements. CloudDBOpsBench further introduces fine-grained process evaluation through expert-guided reference construction, counterexample refinement, and evidence-based assessment. 
Our step-level analysis reveals that agents often understand operational objectives but struggle to achieve them, with this gap varying substantially across database products.
Even fully completed tasks may involve safety violations, redundant exploration, and unsupported conclusions.
Moreover, higher execution costs do not necessarily translate into greater task progress.
CloudDBOpsBench provides a foundation for systematic evaluation and improvement of cloud database operations agents.

\section*{Ethical Considerations and Data Governance}

\noindent\textbf{Data Privacy and De-identification.}
CloudDBOpsBench draws scenario inspiration from recurring operational requirements in TencentDB Agent and historical cloud database support tickets. To strictly protect customer privacy and commercial confidentiality, no raw customer queries, production tables, instance identifiers, IP addresses, account credentials, or verbatim support tickets are included in the benchmark. Instead, real-world incidents are distilled into abstract symptom-and-mechanism templates, and all executable workloads, schemas, and initialization scripts are reconstructed using synthetic data and anonymized SQL templates. Before open-source release, all benchmark artifacts are audited through a three-layer check: (i) automated abstraction during task generation, (ii) deterministic pattern-based scanning to eliminate residual PII, business-specific literals, and internal service endpoints, and (iii) manual review by experienced DBAs and security reviewers.

\noindent\textbf{Safe and Isolated Evaluation.}
Because database operations agents can execute state-changing or potentially destructive actions (as reflected in our SVR analysis), all experiments are conducted in dedicated, isolated, and ephemeral cloud test instances provisioned solely for benchmarking, interacting exclusively through publicly documented database and cloud service interfaces. No production systems or user tenants are accessed during benchmark construction or evaluation.

\begin{acks}
This work is supported by the Renmin University of China--Tencent Collaborative Innovation Laboratory (RDBP202603110003). Xinyi Zhang is the corresponding author.
\end{acks}

\balance
\bibliographystyle{ACM-Reference-Format}
\bibliography{references}

@article{huang2023dbpa,
  author       = {Shiyue Huang and
                  Ziwei Wang and
                  Xinyi Zhang and
                  Yaofeng Tu and
                  Zhongliang Li and
                  Bin Cui},
  title        = {{DBPA:} {A} Benchmark for Transactional Database Performance Anomalies},
  journal      = {Proc. {ACM} Manag. Data},
  volume       = {1},
  number       = {1},
  pages        = {72:1--72:26},
  year         = {2023},
  url          = {https://doi.org/10.1145/3588926},
  doi          = {10.1145/3588926},
  bibsource    = {dblp computer science bibliography, https://dblp.org}
}

@article{zhou2025gaussmaster,
  author       = {Wei Zhou and
                  Ji Sun and
                  Xuanhe Zhou and
                  Guoliang Li and
                  Luyang Liu and
                  Hao Wu and
                  Tianyuan Wang},
  title        = {GaussMaster: An LLM-based Database Copilot System},
  journal      = {CoRR},
  volume       = {abs/2506.23322},
  year         = {2025},
  url          = {https://doi.org/10.48550/arXiv.2506.23322},
  doi          = {10.48550/ARXIV.2506.23322},
  eprinttype   = {arXiv},
  eprint       = {2506.23322},
  bibsource    = {dblp computer science bibliography, https://dblp.org}
}

@inproceedings{singh2024panda,
  author       = {Vikramank Y. Singh and
                  Kapil Vaidya and
                  Vinayshekhar Bannihatti Kumar and
                  Sopan Khosla and
                  Balakrishnan Narayanaswamy and
                  Rashmi Gangadharaiah and
                  Tim Kraska},
  title        = {Panda: Performance Debugging for Databases using {LLM} Agents},
  booktitle    = {14th Conference on Innovative Data Systems Research, {CIDR} 2024,
                  Chaminade, HI, USA, January 14-17, 2024},
  publisher    = {www.cidrdb.org},
  year         = {2024},
  url          = {https://vldb.org/cidrdb/2024/panda-performance-debugging-for-databases-using-llm-agents.html},
  bibsource    = {dblp computer science bibliography, https://dblp.org}
}

@article{chen2025andromeda,
  author       = {Sibei Chen and
                  Ju Fan and
                  Bin Wu and
                  Nan Tang and
                  Chao Deng and
                  Pengyi Wang and
                  Ye Li and
                  Jian Tan and
                  Feifei Li and
                  Jingren Zhou and
                  Xiaoyong Du},
  title        = {Automatic Database Configuration Debugging using Retrieval-Augmented
                  Language Models},
  journal      = {Proc. {ACM} Manag. Data},
  volume       = {3},
  number       = {1},
  pages        = {13:1--13:27},
  year         = {2025},
  url          = {https://doi.org/10.1145/3709663},
  doi          = {10.1145/3709663},
  bibsource    = {dblp computer science bibliography, https://dblp.org}
}

@article{zhou2024dbot,
  author       = {Xuanhe Zhou and
                  Guoliang Li and
                  Zhaoyan Sun and
                  Zhiyuan Liu and
                  Weize Chen and
                  Jianming Wu and
                  Jiesi Liu and
                  Ruohang Feng and
                  Guoyang Zeng},
  title        = {D-Bot: Database Diagnosis System using Large Language Models},
  journal      = {Proc. {VLDB} Endow.},
  volume       = {17},
  number       = {10},
  pages        = {2514--2527},
  year         = {2024},
  url          = {https://www.vldb.org/pvldb/vol17/p2514-li.pdf},
  doi          = {10.14778/3675034.3675043},
  bibsource    = {dblp computer science bibliography, https://dblp.org}
}

@article{chen2026dbabench,
  author       = {Junming Chen and
                  Junyang Jiang and
                  Xu Chen and
                  Zibo Liang and
                  Kai Zheng},
  title        = {DBA-Bench: {A} Production-Fidelity Benchmark for LLM-Based Database
                  Operations Agents},
  journal      = {CoRR},
  volume       = {abs/2607.22165},
  year         = {2026},
  url          = {https://doi.org/10.48550/arXiv.2607.22165},
  doi          = {10.48550/ARXIV.2607.22165},
  eprinttype   = {arXiv},
  eprint       = {2607.22165},
  bibsource    = {dblp computer science bibliography, https://dblp.org}
}

@misc{zhao2026diagdbbench,
      title={DiagDBench: Evaluating Agentic LLMs on Interactive Database Diagnosis and Anomaly Remediation}, 
      author={Xinxin Zhao and Rong Kang and Tieying Zhang and Cuiping Li and Hong Chen and Jing Zhang},
      year={2026},
      eprint={2611.07339},
      archivePrefix={arXiv},
      primaryClass={cs.DB},
      url={https://arxiv.org/abs/2611.07339}, 
}

@misc{tencentdb_agent,
  author       = {{Tencent Cloud}},
  title        = {{TencentDB Agent}},
  year         = {2026},
  howpublished = {\url{https://cloud.tencent.com/product/tdai}},
  note         = {Accessed: November 26, 2026}
}

@inproceedings{hong2026rulers,
  author       = {Yihan Hong and
                  Huaiyuan Yao and
                  Bolin Shen and
                  Wanpeng Xu and
                  Hua Wei and
                  Yushun Dong},
  editor       = {Hung{-}Yi Lee and
                  Sunipa Dev and
                  Junyi Jessy Li and
                  Desmond Elliott},
  title        = {From Rubrics to Reliable Scores: Evidence-Grounded Text Evaluation
                  with {LLM} Judges},
  booktitle    = {Proceedings of the 2026 Conference on Empirical Methods in Natural
                  Language Processing, {EMNLP} 2026, Budapest, Hungary, October 24-29,
                  2026},
  pages        = {13001--13021},
  publisher    = {Association for Computational Linguistics},
  year         = {2026},
  url          = {https://aclanthology.org/2026.emnlp-main.566/},
  bibsource    = {dblp computer science bibliography, https://dblp.org}
}

@misc{mysql,
  author = {{MySQL}},
  howpublished = {\url{https://www.mysql.com/}},
  note = {Accessed: 2026-12-07}
}

@misc{redis,
  author = {{Redis}},
  howpublished = {\url{https://redis.io/}},
  note = {Accessed: 2026-12-07}
}

@misc{tdsqlc,
  author = {{TDSQL-C}},
  howpublished = {\url{https://cloud.tencent.com/product/tdsqlc}},
  note = {Accessed: 2026-12-07}
}

@misc{postgresql,
  author = {{PostgreSQL}},
  howpublished = {\url{https://www.postgresql.org/}},
  note = {Accessed: 2026-12-07}
}

@misc{sqlserver,
  author = {{Microsoft SQL Server}},
  howpublished = {\url{https://www.microsoft.com/en-us/sql-server/}},
  note = {Accessed: 2026-12-07}
}

@misc{mongodb,
  author = {{MongoDB}},
  howpublished = {\url{https://www.mongodb.com/}},
  note = {Accessed: 2026-12-07}
}

@inproceedings{liu2022pinsql,
  author       = {Xiaoze Liu and
                  Zheng Yin and
                  Chao Zhao and
                  Congcong Ge and
                  Lu Chen and
                  Yunjun Gao and
                  Dimeng Li and
                  Ziting Wang and
                  Gaozhong Liang and
                  Jian Tan and
                  Feifei Li},
  title        = {PinSQL: Pinpoint Root Cause SQLs to Resolve Performance Issues in
                  Cloud Databases},
  booktitle    = {38th {IEEE} International Conference on Data Engineering, {ICDE} 2022,
                  Kuala Lumpur, Malaysia, May 9-12, 2022},
  pages        = {2549--2561},
  publisher    = {{IEEE}},
  year         = {2022},
  url          = {https://doi.org/10.1109/ICDE53745.2022.00236},
  doi          = {10.1109/ICDE53745.2022.00236},
  bibsource    = {dblp computer science bibliography, https://dblp.org}
}

@article{ouyang2025rcrank,
  author       = {Biao Ouyang and
                  Yingying Zhang and
                  Hanyin Cheng and
                  Yang Shu and
                  Chenjuan Guo and
                  Bin Yang and
                  Qingsong Wen and
                  Lunting Fan and
                  Christian S. Jensen},
  title        = {RCRank: Multimodal Ranking of Root Causes of Slow Queries in Cloud
                  Database Systems},
  journal      = {Proc. {VLDB} Endow.},
  volume       = {18},
  number       = {4},
  pages        = {1169--1182},
  year         = {2024},
  url          = {https://www.vldb.org/pvldb/vol18/p1169-ouyang.pdf},
  doi          = {10.14778/3717755.3717774},
  bibsource    = {dblp computer science bibliography, https://dblp.org}
}

@article{huang2025opdiag,
  author       = {Shiyue Huang and
                  Ziwei Wang and
                  Yinjun Wu and
                  Yaofeng Tu and
                  Jiankai Wang and
                  Bin Cui},
  title        = {OpDiag: Unveiling Database Performance Anomalies Through Query Operator
                  Attribution},
  journal      = {{IEEE} Trans. Knowl. Data Eng.},
  volume       = {37},
  number       = {6},
  pages        = {3613--3626},
  year         = {2025},
  url          = {https://doi.org/10.1109/TKDE.2025.3557049},
  doi          = {10.1109/TKDE.2025.3557049},
  bibsource    = {dblp computer science bibliography, https://dblp.org}
}

@inproceedings{dias2005addm,
  author       = {Karl Dias and
                  Mark Ramacher and
                  Uri Shaft and
                  Venkateshwaran Venkataramani and
                  Graham Wood},
  title        = {Automatic Performance Diagnosis and Tuning in Oracle},
  booktitle    = {Second Biennial Conference on Innovative Data Systems Research, {CIDR}
                  2005, Asilomar, CA, USA, January 4-7, 2005, Online Proceedings},
  pages        = {84--94},
  publisher    = {www.cidrdb.org},
  year         = {2005},
  url          = {http://cidrdb.org/cidr2005/papers/P07.pdf},
  bibsource    = {dblp computer science bibliography, https://dblp.org}
}

@inproceedings{yoon2016dbsherlock,
  author       = {Dong Young Yoon and
                  Ning Niu and
                  Barzan Mozafari},
  editor       = {Fatma {\"{O}}zcan and
                  Georgia Koutrika and
                  Sam Madden},
  title        = {DBSherlock: {A} Performance Diagnostic Tool for Transactional Databases},
  booktitle    = {Proceedings of the 2016 International Conference on Management of
                  Data, {SIGMOD} Conference 2016, San Francisco, CA, USA, June 26 -
                  July 01, 2016},
  pages        = {1599--1614},
  publisher    = {{ACM}},
  year         = {2016},
  url          = {https://doi.org/10.1145/2882903.2915218},
  doi          = {10.1145/2882903.2915218},
  bibsource    = {dblp computer science bibliography, https://dblp.org}
}

@article{ma2020isquad,
  author       = {Minghua Ma and
                  Zheng Yin and
                  Shenglin Zhang and
                  Sheng Wang and
                  Christopher Zheng and
                  Xinhao Jiang and
                  Hanwen Hu and
                  Cheng Luo and
                  Yilin Li and
                  Nengjun Qiu and
                  Feifei Li and
                  Changcheng Chen and
                  Dan Pei},
  title        = {Diagnosing Root Causes of Intermittent Slow Queries in Large-Scale
                  Cloud Databases},
  journal      = {Proc. {VLDB} Endow.},
  volume       = {13},
  number       = {8},
  pages        = {1176--1189},
  year         = {2020},
  url          = {http://www.vldb.org/pvldb/vol13/p1176-ma.pdf},
  doi          = {10.14778/3389133.3389136},
  bibsource    = {dblp computer science bibliography, https://dblp.org}
}

@inproceedings{yan2025sdn,
  author       = {Lingsen Yan and
                  Bolong Zheng and
                  Junjie Qing and
                  Wenlong You and
                  Tingyang Chen and
                  Zhi Xu and
                  Shuncheng Liu and
                  Kai Zeng and
                  Tao Ye and
                  Xiaofang Zhou},
  title        = {Anomaly Diagnosis with Siamese Discrepancy Networks in Distributed
                  Cloud Databases},
  booktitle    = {41st {IEEE} International Conference on Data Engineering, {ICDE} 2025,
                  Hong Kong, May 19-23, 2025},
  pages        = {4053--4065},
  publisher    = {{IEEE}},
  year         = {2025},
  url          = {https://doi.org/10.1109/ICDE65448.2025.00302},
  doi          = {10.1109/ICDE65448.2025.00302},
  bibsource    = {dblp computer science bibliography, https://dblp.org}
}

@article{wu2025dbpecker,
  author       = {Qingliu Wu and
                  Qingfeng Xiang and
                  Yingxia Shao and
                  Qiyao Luo and
                  Quanqing Xu},
  title        = {DBPecker: {A} Graph-Based Compound Anomaly Diagnosis System for Distributed
                  RDBMSs},
  journal      = {Proc. {VLDB} Endow.},
  volume       = {18},
  number       = {12},
  pages        = {5383--5386},
  year         = {2025},
  url          = {https://www.vldb.org/pvldb/vol18/p5383-wu.pdf},
  doi          = {10.14778/3750601.3750677},
  bibsource    = {dblp computer science bibliography, https://dblp.org}
}

@article{zhou2026dbaiops,
  author       = {Wei Zhou and
                  Peng Sun and
                  Xuanhe Zhou and
                  Qianglei Zang and
                  Ji Xu and
                  Tieying Zhang and
                  Guoliang Li and
                  Fan Wu},
  title        = {DBAIOps: {A} Reasoning LLM-Enhanced Database Operation and Maintenance
                  System using Knowledge Graphs},
  journal      = {Proc. {VLDB} Endow.},
  volume       = {19},
  number       = {6},
  pages        = {1319--1331},
  year         = {2026},
  url          = {https://www.vldb.org/pvldb/vol19/p1319-zhou.pdf},
  bibsource    = {dblp computer science bibliography, https://dblp.org}
}

@inproceedings{chen2025aiopslab,
  author       = {Yinfang Chen and
                  Manish Shetty and
                  Gagan Somashekar and
                  Minghua Ma and
                  Yogesh Simmhan and
                  Jonathan Mace and
                  Chetan Bansal and
                  Rujia Wang and
                  Saravan Rajmohan},
  editor       = {Matei Zaharia and
                  Gauri Joshi and
                  Yingyan (Celine) Lin},
  title        = {AIOpsLab: {A} Holistic Framework to Evaluate {AI} Agents for Enabling
                  Autonomous Clouds},
  booktitle    = {Proceedings of the Eighth Conference on Machine Learning and Systems,
                  MLSys 2025, Santa Clara, CA, USA, May 12-15, 2025},
  publisher    = {OpenReview.net/mlsys.org},
  year         = {2025},
  url          = {https://openreview.net/forum?id=3EXBLwGxtq},
  bibsource    = {dblp computer science bibliography, https://dblp.org}
}

@article{wang2026cloudopsbench,
  author       = {Yilun Wang and
                  Guangba Yu and
                  Haiyu Huang and
                  Zirui Wang and
                  Yujie Huang and
                  Pengfei Chen and
                  Michael R. Lyu},
  title        = {Cloud-OpsBench: {A} Reproducible Benchmark for Agentic Root Cause
                  Analysis in Cloud Systems},
  journal      = {CoRR},
  volume       = {abs/2603.00468},
  year         = {2026},
  url          = {https://doi.org/10.48550/arXiv.2603.00468},
  doi          = {10.48550/ARXIV.2603.00468},
  eprinttype   = {arXiv},
  eprint       = {2603.00468},
  bibsource    = {dblp computer science bibliography, https://dblp.org}
}

@inproceedings{peng2026ruverbench,
  author       = {Yangda Peng and
                  Yunjia Qi and
                  Haotian Xia and
                  Guanzhong He and
                  Xintong Shi and
                  Richeng Xuan and
                  Songyuanyi Lu and
                  Yixian Liu and
                  Zhichao Hu and
                  Lliu Yuhong and
                  Hao Peng},
  editor       = {Hung{-}Yi Lee and
                  Sunipa Dev and
                  Junyi Jessy Li and
                  Desmond Elliott},
  title        = {Can LLM-as-a-Judge Reliably Verify Rubrics in Agentic Scenarios?},
  booktitle    = {Proceedings of the 2026 Conference on Empirical Methods in Natural
                  Language Processing, {EMNLP} 2026, Budapest, Hungary, October 24-29,
                  2026},
  pages        = {49833--49851},
  publisher    = {Association for Computational Linguistics},
  year         = {2026},
  url          = {https://aclanthology.org/2026.emnlp-main.2192/},
  bibsource    = {dblp computer science bibliography, https://dblp.org}
}

@inproceedings{yao2023react,
  author       = {Shunyu Yao and
                  Jeffrey Zhao and
                  Dian Yu and
                  Nan Du and
                  Izhak Shafran and
                  Karthik R. Narasimhan and
                  Yuan Cao},
  title        = {ReAct: Synergizing Reasoning and Acting in Language Models},
  booktitle    = {The Eleventh International Conference on Learning Representations,
                  {ICLR} 2023, Kigali, Rwanda, May 1-5, 2023},
  publisher    = {OpenReview.net},
  year         = {2023},
  url          = {https://openreview.net/forum?id=WE\_vluYUL-X},
  bibsource    = {dblp computer science bibliography, https://dblp.org}
}

@article{chen2026dbagent,
  author       = {Xu Chen and
                  Junming Chen and
                  Shuncheng Liu and
                  Yuyang Xia and
                  Zibo Liang and
                  Xiaoming Qin and
                  Kai Zeng and
                  Han Su and
                  Kai Zheng},
  title        = {DBAgent: An RL-Based Agent for Autonomous Database Operations and
                  Maintenance},
  journal      = {Proc. {VLDB} Endow.},
  volume       = {19},
  number       = {12},
  pages        = {3928--3940},
  year         = {2026},
  url          = {https://www.vldb.org/pvldb/vol19/p3928-chen.pdf},
  bibsource    = {dblp computer science bibliography, https://dblp.org}
}

@inproceedings{pavlo2017selfdriving,
  author       = {Andrew Pavlo and
                  Gustavo Angulo and
                  Joy Arulraj and
                  Haibin Lin and
                  Jiexi Lin and
                  Lin Ma and
                  Prashanth Menon and
                  Todd C. Mowry and
                  Matthew Perron and
                  Ian Quah and
                  Siddharth Santurkar and
                  Anthony Tomasic and
                  Skye Toor and
                  Dana Van Aken and
                  Ziqi Wang and
                  Yingjun Wu and
                  Ran Xian and
                  Tieying Zhang},
  title        = {Self-Driving Database Management Systems},
  booktitle    = {8th Biennial Conference on Innovative Data Systems Research, {CIDR}
                  2017, Chaminade, CA, USA, January 8-11, 2017, Online Proceedings},
  publisher    = {www.cidrdb.org},
  year         = {2017},
  url          = {http://cidrdb.org/cidr2017/papers/p42-pavlo-cidr17.pdf},
  bibsource    = {dblp computer science bibliography, https://dblp.org}
}

@misc{oracle2019dba,
  author = {{Oracle}},
  title = {Concepts for Database Administrators},
  howpublished = {Oracle Database 19c Documentation},
  url = {https://docs.oracle.com/en/database/oracle/oracle-database/19/cncpt/concepts-for-database-administrators.html},
  note = {Accessed: 2026-12-08}
}

@inproceedings{verbitski2017aurora,
  author       = {Alexandre Verbitski and
                  Anurag Gupta and
                  Debanjan Saha and
                  Murali Brahmadesam and
                  Kamal Gupta and
                  Raman Mittal and
                  Sailesh Krishnamurthy and
                  Sandor Maurice and
                  Tengiz Kharatishvili and
                  Xiaofeng Bao},
  editor       = {Semih Salihoglu and
                  Wenchao Zhou and
                  Rada Chirkova and
                  Jun Yang and
                  Dan Suciu},
  title        = {Amazon Aurora: Design Considerations for High Throughput Cloud-Native
                  Relational Databases},
  booktitle    = {Proceedings of the 2017 {ACM} International Conference on Management
                  of Data, {SIGMOD} Conference 2017, Chicago, IL, USA, May 14-19, 2017},
  pages        = {1041--1052},
  publisher    = {{ACM}},
  year         = {2017},
  url          = {https://doi.org/10.1145/3035918.3056101},
  doi          = {10.1145/3035918.3056101},
  bibsource    = {dblp computer science bibliography, https://dblp.org}
}

@inproceedings{curino2011relcloud,
  author       = {Carlo Curino and
                  Evan P. C. Jones and
                  Raluca A. Popa and
                  Nirmesh Malviya and
                  Eugene Wu and
                  Samuel Madden and
                  Hari Balakrishnan and
                  Nickolai Zeldovich},
  title        = {Relational Cloud: a Database Service for the cloud},
  booktitle    = {Fifth Biennial Conference on Innovative Data Systems Research, {CIDR}
                  2011, Asilomar, CA, USA, January 9-12, 2011, Online Proceedings},
  pages        = {235--240},
  publisher    = {www.cidrdb.org},
  year         = {2011},
  url          = {http://cidrdb.org/cidr2011/Papers/CIDR11\_Paper33.pdf},
  bibsource    = {dblp computer science bibliography, https://dblp.org}
}

@article{dong2024cloudnative,
  author       = {Haowen Dong and
                  Chao Zhang and
                  Guoliang Li and
                  Huanchen Zhang},
  title        = {Cloud-Native Databases: {A} Survey},
  journal      = {{IEEE} Trans. Knowl. Data Eng.},
  volume       = {36},
  number       = {12},
  pages        = {7772--7791},
  year         = {2024},
  url          = {https://doi.org/10.1109/TKDE.2024.3397508},
  doi          = {10.1109/TKDE.2024.3397508},
  bibsource    = {dblp computer science bibliography, https://dblp.org}
}

@inproceedings{antonopoulos2019socrates,
  author       = {Panagiotis Antonopoulos and
                  Alex Budovski and
                  Cristian Diaconu and
                  Alejandro Hernandez Saenz and
                  Jack Hu and
                  Hanuma Kodavalla and
                  Donald Kossmann and
                  Sandeep Lingam and
                  Umar Farooq Minhas and
                  Naveen Prakash and
                  Vijendra Purohit and
                  Hugh Qu and
                  Chaitanya Sreenivas Ravella and
                  Krystyna Reisteter and
                  Sheetal Shrotri and
                  Dixin Tang and
                  Vikram Wakade},
  editor       = {Peter Boncz and
                  Stefan Manegold and
                  Anastasia Ailamaki and
                  Amol Deshpande and
                  Tim Kraska},
  title        = {Socrates: The New {SQL} Server in the Cloud},
  booktitle    = {Proceedings of the 2019 International Conference on Management of
                  Data, {SIGMOD} Conference 2019, Amsterdam, The Netherlands, June 30
                  - July 5, 2019},
  pages        = {1743--1756},
  publisher    = {{ACM}},
  year         = {2019},
  url          = {https://doi.org/10.1145/3299869.3314047},
  doi          = {10.1145/3299869.3314047},
  bibsource    = {dblp computer science bibliography, https://dblp.org}
}

@article{zhao2023llmsurvey,
  author       = {Wayne Xin Zhao and
                  Kun Zhou and
                  Junyi Li and
                  Tianyi Tang and
                  Zican Dong and
                  Yupeng Hou and
                  Beichen Zhang and
                  Yingqian Min and
                  Junjie Zhang and
                  Peiyu Liu and
                  Xiaolei Wang and
                  Yifan Du and
                  Chen Yang and
                  Yushuo Chen and
                  Zhipeng Chen and
                  Jinhao Jiang and
                  Ruiyang Ren and
                  Yifan Li and
                  Xinyu Tang and
                  Zikang Liu and
                  Yiwen Hu and
                  Jian{-}Yun Nie and
                  Ji{-}Rong Wen},
  title        = {A Survey of Large Language Models},
  journal      = {Frontiers Comput. Sci.},
  volume       = {20},
  number       = {12},
  pages        = {2012627},
  year         = {2026},
  url          = {https://doi.org/10.1007/s11704-026-60308-3},
  doi          = {10.1007/S11704-026-60308-3},
  bibsource    = {dblp computer science bibliography, https://dblp.org}
}

@article{li2024llmdatamanagement,
  author       = {Guoliang Li and
                  Xuanhe Zhou and
                  Xinyang Zhao},
  title        = {{LLM} for Data Management},
  journal      = {Proc. {VLDB} Endow.},
  volume       = {17},
  number       = {12},
  pages        = {4213--4216},
  year         = {2024},
  url          = {https://www.vldb.org/pvldb/vol17/p4213-li.pdf},
  doi          = {10.14778/3685800.3685838},
  bibsource    = {dblp computer science bibliography, https://dblp.org}
}

@inproceedings{brown2020language,
  author       = {Tom B. Brown and
                  Benjamin Mann and
                  Nick Ryder and
                  Melanie Subbiah and
                  Jared Kaplan and
                  Prafulla Dhariwal and
                  Arvind Neelakantan and
                  Pranav Shyam and
                  Girish Sastry and
                  Amanda Askell and
                  Sandhini Agarwal and
                  Ariel Herbert{-}Voss and
                  Gretchen Krueger and
                  Tom Henighan and
                  Rewon Child and
                  Aditya Ramesh and
                  Daniel M. Ziegler and
                  Jeffrey Wu and
                  Clemens Winter and
                  Christopher Hesse and
                  Mark Chen and
                  Eric Sigler and
                  Mateusz Litwin and
                  Scott Gray and
                  Benjamin Chess and
                  Jack Clark and
                  Christopher Berner and
                  Sam McCandlish and
                  Alec Radford and
                  Ilya Sutskever and
                  Dario Amodei},
  editor       = {Hugo Larochelle and
                  Marc'Aurelio Ranzato and
                  Raia Hadsell and
                  Maria{-}Florina Balcan and
                  Hsuan{-}Tien Lin},
  title        = {Language Models are Few-Shot Learners},
  booktitle    = {Advances in Neural Information Processing Systems 33: Annual Conference
                  on Neural Information Processing Systems 2020, NeurIPS 2020, December
                  6-12, 2020, virtual},
  year         = {2020},
  url          = {https://proceedings.neurips.cc/paper/2020/hash/1457c0d6bfcb4967418bfb8ac142f64a-Abstract.html},
  bibsource    = {dblp computer science bibliography, https://dblp.org}
}

@article{li2024llmr2,
  author       = {Zhaodonghui Li and
                  Haitao Yuan and
                  Huiming Wang and
                  Gao Cong and
                  Lidong Bing},
  title        = {{LLM-R2:} {A} Large Language Model Enhanced Rule-based Rewrite System
                  for Boosting Query Efficiency},
  journal      = {Proc. {VLDB} Endow.},
  volume       = {18},
  number       = {1},
  pages        = {53--65},
  year         = {2024},
  url          = {https://www.vldb.org/pvldb/vol18/p53-yuan.pdf},
  doi          = {10.14778/3696435.3696440},
  bibsource    = {dblp computer science bibliography, https://dblp.org}
}

@article{sun2025rbot,
  author       = {Zhaoyan Sun and
                  Xuanhe Zhou and
                  Guoliang Li and
                  Xiang Yu and
                  Jianhua Feng and
                  Yong Zhang},
  title        = {R-Bot: An LLM-based Query Rewrite System},
  journal      = {Proc. {VLDB} Endow.},
  volume       = {18},
  number       = {12},
  pages        = {5031--5044},
  year         = {2025},
  url          = {https://www.vldb.org/pvldb/vol18/p5031-li.pdf},
  doi          = {10.14778/3750601.3750625},
  bibsource    = {dblp computer science bibliography, https://dblp.org}
}

@article{fathollahzadeh2026resequel,
  author       = {Saeed Fathollahzadeh and
                  Essam Mansour and
                  Matthias Boehm},
  title        = {ReSequel: Robust LLM-assisted Query Rewriting and Optimization using
                  Templatization and Sampling},
  journal      = {Proc. {VLDB} Endow.},
  volume       = {19},
  number       = {10},
  pages        = {2880--2893},
  year         = {2026},
  url          = {https://www.vldb.org/pvldb/vol19/p2880-fathollahzadeh.pdf},
  bibsource    = {dblp computer science bibliography, https://dblp.org}
}

@article{marcus2021bao,
  author       = {Ryan Marcus and
                  Parimarjan Negi and
                  Hongzi Mao and
                  Nesime Tatbul and
                  Mohammad Alizadeh and
                  Tim Kraska},
  title        = {Bao: Making Learned Query Optimization Practical},
  journal      = {{SIGMOD} Rec.},
  volume       = {51},
  number       = {1},
  pages        = {6--13},
  year         = {2022},
  url          = {https://doi.org/10.1145/3542700.3542703},
  doi          = {10.1145/3542700.3542703},
  bibsource    = {dblp computer science bibliography, https://dblp.org}
}

@article{woltmann2023fastgres,
  author       = {Lucas Woltmann and
                  Jerome Thiessat and
                  Claudio Hartmann and
                  Dirk Habich and
                  Wolfgang Lehner},
  title        = {FASTgres: Making Learned Query Optimizer Hinting Effective},
  journal      = {Proc. {VLDB} Endow.},
  volume       = {16},
  number       = {11},
  pages        = {3310--3322},
  year         = {2023},
  url          = {https://www.vldb.org/pvldb/vol16/p3310-habich.pdf},
  doi          = {10.14778/3611479.3611528},
  bibsource    = {dblp computer science bibliography, https://dblp.org}
}

@inproceedings{liu2026llm4hint,
  author       = {Suchen Liu and
                  Yang Lin and
                  Yinjun Han and
                  Jun Gao},
  title        = {LLM4Hint: Leveraging Large Language Models for Hint Recommendation
                  in Offline Query Optimization},
  booktitle    = {42nd {IEEE} International Conference on Data Engineering, {ICDE} 2026,
                  Montreal, QC, Canada, May 4-8, 2026},
  pages        = {1803--1816},
  publisher    = {{IEEE}},
  year         = {2026},
  url          = {https://doi.org/10.1109/ICDE65706.2026.00137},
  doi          = {10.1109/ICDE65706.2026.00137},
  bibsource    = {dblp computer science bibliography, https://dblp.org}
}

@inproceedings{zhao2026llmia,
  author       = {Xinxin Zhao and
                  Xinmei Huang and
                  Haoyang Li and
                  Jing Zhang and
                  Shuai Wang and
                  Tieying Zhang and
                  Jianjun Chen and
                  Rui Shi and
                  Cuiping Li and
                  Hong Chen},
  title        = {Llmia: an Out-Of-The-Box Index Advisor Via in-Context Learning With
                  Llms},
  booktitle    = {42nd {IEEE} International Conference on Data Engineering, {ICDE} 2026,
                  Montreal, QC, Canada, May 4-8, 2026},
  pages        = {2957--2970},
  publisher    = {{IEEE}},
  year         = {2026},
  url          = {https://doi.org/10.1109/ICDE65706.2026.00220},
  doi          = {10.1109/ICDE65706.2026.00220},
  bibsource    = {dblp computer science bibliography, https://dblp.org}
}

@inproceedings{lyu2025llm4ia,
  author       = {Xian Lyu and
                  Junbiao Zhang and
                  Yihang Zheng and
                  Guoliang Li and
                  Chen Lin},
  editor       = {Meeyoung Cha and
                  Chanyoung Park and
                  Noseong Park and
                  Carl Yang and
                  Senjuti Basu Roy and
                  Jessie Li and
                  Jaap Kamps and
                  Kijung Shin and
                  Bryan Hooi and
                  Lifang He},
  title        = {{LLM4IA:} Index Advising Via Large Language Models},
  booktitle    = {Proceedings of the 34th {ACM} International Conference on Information
                  and Knowledge Management, {CIKM} 2025, Seoul, Republic of Korea, November
                  10-14, 2025},
  pages        = {6673--6677},
  publisher    = {{ACM}},
  year         = {2025},
  url          = {https://doi.org/10.1145/3746252.3761475},
  doi          = {10.1145/3746252.3761475},
  bibsource    = {dblp computer science bibliography, https://dblp.org}
}

@article{lao2024gptuner,
  author       = {Jiale Lao and
                  Yibo Wang and
                  Yufei Li and
                  Jianping Wang and
                  Yunjia Zhang and
                  Zhiyuan Cheng and
                  Wanghu Chen and
                  Mingjie Tang and
                  Jianguo Wang},
  title        = {GPTuner: {A} Manual-Reading Database Tuning System via GPT-Guided
                  Bayesian Optimization},
  journal      = {Proc. {VLDB} Endow.},
  volume       = {17},
  number       = {8},
  pages        = {1939--1952},
  year         = {2024},
  url          = {https://www.vldb.org/pvldb/vol17/p1939-tang.pdf},
  doi          = {10.14778/3659437.3659449},
  bibsource    = {dblp computer science bibliography, https://dblp.org}
}

@article{li2026agenttune,
  author       = {Yiyan Li and
                  Haoyang Li and
                  Jing Zhang and
                  Renata Borovica{-}Gajic and
                  Shuai Wang and
                  Tieying Zhang and
                  Jianjun Chen and
                  Rui Shi and
                  Cuiping Li and
                  Hong Chen},
  title        = {AgentTune: An Agent-Based Large Language Model Framework for Database
                  Knob Tuning},
  journal      = {Proc. {ACM} Manag. Data},
  volume       = {3},
  number       = {6},
  pages        = {293:1--293:29},
  year         = {2025},
  url          = {https://doi.org/10.1145/3769758},
  doi          = {10.1145/3769758},
  bibsource    = {dblp computer science bibliography, https://dblp.org}
}

@article{zhang2026sysinsight,
  author       = {Xinyi Zhang and
                  Tiantian Chen and
                  Zhentao Han and
                  Zhaoyan Hong and
                  Wei Lu and
                  Sheng Wang and
                  Mo Sha and
                  Anni Wang and
                  Yakun Zhang and
                  Shuang Liu and
                  Feifei Li and
                  Xiaoyong Du},
  title        = {Why Database Manuals Are Not Enough: Efficient and Reliable Configuration
                  Tuning for DBMSs via Code-Driven {LLM} Agents},
  journal      = {Proc. {VLDB} Endow.},
  volume       = {19},
  number       = {6},
  pages        = {1358--1371},
  year         = {2026},
  url          = {https://www.vldb.org/pvldb/vol19/p1358-zhang.pdf},
  bibsource    = {dblp computer science bibliography, https://dblp.org}
}

@article{narasayya2023flexible,
  author       = {Pankaj Arora and
                  Surajit Chaudhuri and
                  Sudipto Das and
                  Junfeng Dong and
                  Cyril George and
                  Ajay Kalhan and
                  Arnd Christian K{\"{o}}nig and
                  Willis Lang and
                  Changsong Li and
                  Feng Li and
                  Jiaqi Liu and
                  Lukas M. Maas and
                  Akshay Mata and
                  Ishai Menache and
                  Justin Moeller and
                  Vivek R. Narasayya and
                  Matthaios Olma and
                  Morgan Oslake and
                  Elnaz Rezai and
                  Yi Shan and
                  Manoj Syamala and
                  Shize Xu and
                  Vasileios Zois},
  title        = {Flexible Resource Allocation for Relational Database-as-a-Service},
  journal      = {Proc. {VLDB} Endow.},
  volume       = {16},
  number       = {13},
  pages        = {4202--4215},
  year         = {2023},
  url          = {https://www.vldb.org/pvldb/vol16/p4202-narasayya.pdf},
  doi          = {10.14778/3625054.3625058},
  bibsource    = {dblp computer science bibliography, https://dblp.org}
}

@inproceedings{cao2021polardb,
  author       = {Wei Cao and
                  Yingqiang Zhang and
                  Xinjun Yang and
                  Feifei Li and
                  Sheng Wang and
                  Qingda Hu and
                  Xuntao Cheng and
                  Zongzhi Chen and
                  Zhenjun Liu and
                  Jing Fang and
                  Bo Wang and
                  Yuhui Wang and
                  Haiqing Sun and
                  Ze Yang and
                  Zhushi Cheng and
                  Sen Chen and
                  Jian Wu and
                  Wei Hu and
                  Jianwei Zhao and
                  Yusong Gao and
                  Songlu Cai and
                  Yunyang Zhang and
                  Jiawang Tong},
  editor       = {Guoliang Li and
                  Zhanhuai Li and
                  Stratos Idreos and
                  Divesh Srivastava},
  title        = {PolarDB Serverless: {A} Cloud Native Database for Disaggregated Data
                  Centers},
  booktitle    = {{SIGMOD} '21: International Conference on Management of Data, Virtual
                  Event, China, June 20-25, 2021},
  pages        = {2477--2489},
  publisher    = {{ACM}},
  year         = {2021},
  url          = {https://doi.org/10.1145/3448016.3457560},
  doi          = {10.1145/3448016.3457560},
  bibsource    = {dblp computer science bibliography, https://dblp.org}
}

@inproceedings{arkhangelskiy2026aurora,
  author       = {Dmitry Arkhangelskiy and
                  Saikiran Avula and
                  Sachit Batra and
                  Jin Chen and
                  Radwan Deeb and
                  Alexey Gotsman and
                  Upendra Gowda and
                  Haritabh Gupta and
                  Benoit Hudzia and
                  Rishabh Jain and
                  Kaumudi Kaushik and
                  Aravind Kumar Kumar and
                  Sergey Melnik and
                  Saleem Mohideen and
                  Sharique Muhammed and
                  Davor Prugovecki and
                  Sanjay Shanthakumar and
                  Sagar Shedge and
                  Anand Kumar Thakur and
                  David Wein},
  title        = {Aurora PostgreSQL Limitless Database: Building a Highly Scalable {OLTP}
                  Database},
  booktitle    = {Companion of the International Conference on Management of Data, {SIGMOD}
                  Companion 2026, Bengaluru, India, 31 May 2026 - 5 June 2026},
  pages        = {175--187},
  publisher    = {{ACM}},
  year         = {2026},
  url          = {https://doi.org/10.1145/3788853.3803089},
  doi          = {10.1145/3788853.3803089},
  bibsource    = {dblp computer science bibliography, https://dblp.org}
}

@misc{tencent_cloud,
  author = {{Tencent Cloud}},
  title = {{Tencent Cloud Database Services}},
  howpublished = {\url{https://cloud.tencent.com/product/tencentdb-catalog}},
  note = {Accessed: 2026-12-08}
}

@misc{tpch,
  author = {{Transaction Processing Performance Council}},
  title = {{TPC-H Benchmark}},
  howpublished = {\url{https://www.tpc.org/tpch/}},
  note = {Accessed: 2026-12-08}
}

@misc{dbot_github,
  author = {{D-Bot}},
  title = {{DB-GPT}},
  howpublished = {\url{https://github.com/TsinghuaDatabaseGroup/DB-GPT}},
  note = {Accessed: 2026-12-08}
}

@misc{dbaiops_github,
  author = {{DBAIOps}},
  title = {{DBAIOps}},
  howpublished = {\url{https://github.com/OpenDataBox/DBAIOps}},
  note = {Accessed: 2026-12-08}
}

@article{job,
  author       = {Viktor Leis and
                  Andrey Gubichev and
                  Atanas Mirchev and
                  Peter Boncz and
                  Alfons Kemper and
                  Thomas Neumann},
  title        = {How Good Are Query Optimizers, Really?},
  journal      = {Proc. {VLDB} Endow.},
  volume       = {9},
  number       = {3},
  pages        = {204--215},
  year         = {2015},
  url          = {http://www.vldb.org/pvldb/vol9/p204-leis.pdf},
  doi          = {10.14778/2850583.2850594},
  bibsource    = {dblp computer science bibliography, https://dblp.org}
}

@misc{cdbopsbench_github,
    title = {{CloudDBOpsBench}},
    howpublished = {\url{https://github.com/DBXAI/CloudDBOpsBench}}
}

\end{document}